\pdfoutput=1
\RequirePackage{fix-cm}
\documentclass[preprint,12pt]{elsarticle}
\usepackage{amsmath,amssymb}
\usepackage{booktabs}
\usepackage{graphicx}
\usepackage{array}
\usepackage{xcolor}
\usepackage{tikz}
\usetikzlibrary{calc}
\usepackage[colorlinks=true,linkcolor=blue!50!black,citecolor=blue!50!black,urlcolor=blue!50!black]{hyperref}

\newsavebox{\symVertex}
\newsavebox{\symBare}
\newsavebox{\symMean}
\newsavebox{\symCorr}
\newsavebox{\symGrain}
\newsavebox{\symLocal}
\AtBeginDocument{%
\savebox{\symVertex}{\tikz[baseline=-0.5ex]{\node[circle,fill=black,inner sep=1.3pt]{};}}%
\savebox{\symBare}{\tikz[baseline=-0.5ex]{\draw[line width=0.5pt](0,0)--(0.5,0);}}%
\savebox{\symMean}{\tikz[baseline=-0.5ex]{\draw[line width=1.6pt](0,0)--(0.5,0);}}%
\savebox{\symCorr}{\tikz[baseline=-0.5ex]{\draw[dashed,line width=0.5pt](0,0) to[out=60,in=120] (0.5,0);}}%
\savebox{\symGrain}{\tikz[baseline=-0.5ex]{\node[rectangle,draw,fill=white,inner sep=1.6pt]{};}}%
\savebox{\symLocal}{\tikz[baseline=-0.5ex]{\draw[double,double distance=1.1pt,line width=0.5pt](0,0)--(0.5,0);}}%
}

\newcommand{\Lam}{\Lambda}
\newcommand{\bLam}{\boldsymbol{\Lambda}}
\newcommand{\bchi}{\boldsymbol{\chi}}
\newcommand{\btau}{\boldsymbol{\tau}}
\newcommand{\bsigma}{\boldsymbol{\sigma}}
\newcommand{\bXi}{\boldsymbol{\Xi}}
\newcommand{\bGamma}{\boldsymbol{\Gamma}}

\newcommand{\bI}{\mathbf{I}}
\newcommand{\bq}{\mathbf{q}}
\newcommand{\bH}{\mathbf{H}}
\newcommand{\bV}{\mathbf{V}}
\newcommand{\bB}{\mathbf{B}}

\newcommand{\bC}{\mathbf{C}}
\newcommand{\bP}{\mathbf{P}}
\newcommand{\bE}{\mathbf{E}}
\newcommand{\bF}{\mathbf{F}}
\newcommand{\bG}{\mathbf{G}}

\newcommand{\bX}{\mathbf{X}}

\newcommand{\bsM}{\boldsymbol{\mathsf{M}}}

\newcommand{\nuL}{\nu_{\Lambda}}
\newcommand{\nub}{\bar\nu}
\newcommand{\Cb}{\bar C}
\newcommand{\bCb}{\bar {\mathbf C}}
\newcommand{\Co}{C^{\circ}}
\newcommand{\bCo}{\mathbf{C}^{\circ}}
\newcommand{\avg}[1]{\langle #1\rangle}
\newcommand{\dd}{\mathrm{d}}
\newcommand{\ii}{\mathrm{i}}
\newcommand{\cA}{\mathcal{A}}
\newcommand{\cB}{\mathcal{B}}
\newcommand{\cC}{\mathcal{C}}
\newcommand{\artanh}{\operatorname{artanh}}
\newcommand{\Imag}{\operatorname{Im}}
\newcommand{\Real}{\operatorname{Re}}

\title{An energy formulation of elastic-wave scattering in polycrystals: closed-form dispersion relations and the self-consistent limit}
\author[psu]{Christopher M. Kube\texorpdfstring{\corref{cor}}{}}
\ead{kube@psu.edu}
\author[psu]{Nathan A. Leo}
\author[lanl]{Ricardo A. Lebensohn}
\cortext[cor]{Corresponding author}
\affiliation[psu]{organization={Department of Engineering Science and Mechanics, The Pennsylvania State University},city={University Park},state={PA},postcode={16802},country={USA}}
\affiliation[lanl]{organization={Theoretical Division, Los Alamos National Laboratory},city={Los Alamos},state={NM},postcode={87545},country={USA}}
\date{}

\journal{Journal of the Mechanics and Physics of Solids}

\makeatletter
\def\ps@pprintTitle{\let\@oddhead\@empty\let\@evenhead\@empty\let\@oddfoot\@empty\let\@evenfoot\@empty}
\makeatother
\begin{document}
\begin{frontmatter}

\begin{abstract}
The standard displacement-based theory of elastic-wave scattering in polycrystals loses accuracy for crystallites with a large elastic anisotropy (for cubic crystals, deviation of Zener ratio from 1). Against finite-element simulations it underestimates the low-frequency attenuation to nearly a factor of three and the phase velocity to 2.4\%. It expands elastic stiffness fluctuations about the Voigt average. The presented theory rewrites the problem as a Schr\"odinger equation for the velocity and an energy-weighted stress with the tensor square root of the stiffness as the fluctuating expansion quantity. For an exponential correlation function its lowest-order (Bourret) dispersion relation is the standard closed form with a shifted reference medium, an effective anisotropy, and a single algebraic resummation factor. It independently reproduces published finite-element phase velocities in the Rayleigh region within 0.2\% for Zener ratios from 0.25 to 9. We extend the Rayleigh, stochastic and geometric asymptotes to the new relations, give closed forms for all three branches, and correct four misprints in the equations of Stanke and Kino. In the Rayleigh limit the Bourret approximation is the second-order term of Kr\"oner's local series. The quasi-static velocity error of the standard theory is traced to the third-order single-grain term, which is odd in the anisotropy and of order 3/2 in the elastic scattering factor. Summing the single-grain terms with a self-consistent reference gives an equation of the form of the long-wave limit of the dynamic self-consistent scheme of Sabina and Willis with the grain size obeying the polycrystal's two-point correlation function.
\end{abstract}

\begin{keyword}
polycrystal \sep ultrasonic scattering \sep elastic waves \sep self-consistent \sep Bourret approximation \sep Hashin--Shtrikman bounds
\end{keyword}
\end{frontmatter}

\section{Introduction}

Ultrasonic attenuation and phase velocity in polycrystals are modeled by solving the Dyson equation for the mean Green's function \cite{KaralKeller,Frisch,StankeKino,Weaver}. Seismologists use the same theory for polycrystalline mineral aggregates \cite{CalvetMargerin}. The standard treatment starts from the displacement equation, takes the stiffness fluctuation about the Voigt average as the small quantity, and keeps the lowest non-vanishing term of the self-energy. This truncation is known as the Bourret approximation, the first-order smoothing approximation (FOSA) \cite{Weaver}, or the second-order approximation (SOA) \cite{Huang2022}. Higher-order smoothing has been developed by Roy and Kube \cite{RoyKube}. Huang, Rokhlin and Lowe have recently given the Bourret dispersion relation in closed form for an exponential correlation function \cite{HRLclosed}.

Finite-element (FE) simulations have quantified the errors of the standard theory. For strongly anisotropic cubic materials with Zener ratio $A>1$, the displacement theory underestimates the low-frequency attenuation by up to a factor of nearly three and misses the phase velocity by up to 2.4\%, while for $A<1$ it remains accurate \cite{Huang2022}. Huang \emph{et al.} \cite{Huang2022} corrected this with a semi-analytical factor whose coefficients were fit to the simulations. Huang, Rokhlin and Lowe \cite{HRLappraise} later compared quasi-static velocities for 10\,390 materials. In the standard displacement theory this velocity is linear in an elastic scattering factor. The FE and self-consistent velocities agree with each other but are not linear in the scattering factor. They accounted for the departure from linearity by adding to the standard theory a quadratic term, which required separate fitting coefficients for $A<1$ and $A>1$, respectively. Section~\ref{sec:sc} derives the leading term of this departure, which is of order $3/2$ in the scattering factor and naturally changes sign with the anisotropy.

The self-consistent estimate is that of Hershey and Kr\"oner \cite{Hershey,Kroner1958}, which the standard theory does not reproduce at low frequency. Kube and Turner used self-consistent definitions of the reference stiffness inside the second-order attenuation model \cite{KubeTurner,KubeTurnerWM}. The present work differs in that the self-consistent result is obtained by summing the scattering series itself (Section~\ref{sec:sc}). Strong-fluctuation theories reach a self-consistent medium in a related way \cite{RyzhovTamoikin,TsangKong}. They remove the singular local part of the Green's function, which makes the comparison medium self-consistent at zeroth order. The attenuation then follows from the next term. Zhuck and Lakhtakia developed this approach for elastic solids \cite{ZhuckLakhtakia}. Dynamic self-consistent schemes that embed a spherical grain in an effective medium were given for polycrystals by Sabina and Willis \cite{SabinaWillis1993} and by Kanaun \cite{Kanaun1996}. Section~\ref{sec:allorders} relates the present result to these.

The paper is organized around four results. First, the scattering problem is posed in an \emph{energy formulation} (Section~\ref{sec:energy}), a Hermitian form of elastodynamics that is of first order in time and whose state is the velocity and a stress weighted by the square root of the compliance. Hamiltonian forms of this kind are established for isotropic disorder \cite{RPK,TvT}. To our knowledge they have not been applied to polycrystals, where each grain is anisotropic and the fluctuation is a rotated fourth-rank tensor, nor has the tensor square root been kept exactly. Second, in the Bourret approximation the energy formulation is solved in closed form for an exponential correlation function, including its full nine-component dispersion relation (Sections~\ref{sec:Bourret} and~\ref{sec:closed}). Third, the Rayleigh, stochastic, and geometric asymptotes that Huang, Rokhlin, and Lowe derived for the displacement formulation \cite{HRLclosed} are extended to the energy formulation and approximate closed forms are given for all three branches of each dispersion relation (Section~\ref{sec:asym}). Section~\ref{sec:fe} compares these Bourret relations with published FE data. Independent simulations of lithium with a different numerical scheme confirm the low-frequency behavior. Fourth, going beyond the Bourret approximation, the Rayleigh limit is connected order by order to Kr\"oner's series for the effective modulus \cite{Kroner} and to the self-consistent equation in the form given by Kube and Turner \cite{KubeTurner}, which identifies the third-order single-grain term as the leading low-frequency error of the standard theory. This leads to a self-consistent Rayleigh attenuation and to a classification of self-energy terms according to whether they enter the self-consistent result (Section~\ref{sec:sc}). That section closes with a comparison of the self-consistent Rayleigh attenuation with the FE data.

The energy and displacement (standard) formulations are distinct as will be shown. In the displacement formulation the stiffness fluctuates about the Voigt average while the energy formulation uses the square-root stiffness fluctuation about its own average. Unless stated otherwise the self-energy is truncated at the Bourret level in both. Within the energy formulation we further distinguish the full nine-component dispersion relation from a reduced relation that drops a fourth-order remainder. The displacement and energy formulations describe the same field and their infinite-order scattering series sum to the same result. However, truncation at the same order, e.g., second order for Bourret, yields different results because the two series are expansions in different variables about different reference media.

\section{Energy formulation}
\label{sec:energy}

This section rewrites elastodynamics in the form used throughout the paper.
Section~\ref{sec:gov} poses the equations of motion as a first-order, Hermitian system
for the velocity and an energy-weighted stress, whose Green's function contains the
displacement Green's function of the standard theory as one matrix block. The two formulations
therefore describe the same elastodynamic field and differ only in which stiffness quantity is treated as the
fluctuation. Section~\ref{sec:cubic} specializes to cubic crystallites. The square root of a cubic stiffness tensor is again cubic so the orientation statistics of the standard theory carry over. The average of this root stiffness defines a new reference medium, the bare medium, which is softer than the Voigt average. The section closes with three identities on which the rest of the paper is based.

\subsection{Governing equations}
\label{sec:gov}

For a lossless solid with density $\rho$ and stiffness $C_{ijkl}(\mathbf x)$, the velocity $v_i$ and stress $\sigma_{ij}$ obey ($f_i$ is the body force density)
\begin{equation}
\rho\,\dot v_i=\partial_j\sigma_{ij}+f_i,\qquad \dot\sigma_{ij}=C_{ijkl}\,\partial_l v_k .
\end{equation}
Let $\bLam(\mathbf x)$ be the symmetric positive-definite fourth-rank tensor with $\Lam_{ijmn}\Lam_{mnkl}=C_{ijkl}$ and define the energy-weighted stress $\btau$ through $\sigma_{ij}=\Lam_{ijkl}\tau_{kl}$. With uniform density absorbed into the units ($\rho=1$) the $9\times1$ state vector $\bq=(\mathbf v,\btau)$ obeys
\begin{equation}
\ii\,\partial_t \bq = \bH\bq + \ii\begin{pmatrix}\mathbf f \\ \mathbf 0\end{pmatrix}.
\label{eq:schrod}
\end{equation}
The $9\times9$ operator $\bH$ is the Hamiltonian of the polycrystalline system and the mechanical
energy $\tfrac12\langle\bq|\bq\rangle$, with
$\langle\bq'|\bq\rangle=\int\dd^3x\,(v_i'^{*}v_i+\tau_{ij}'^{*}\tau_{ij})$,
must be conserved because $\bH$ is Hermitian in this inner product (see below). The split of $\bH$ into a homogeneous part and a perturbation and the explicit form of each are given in~\ref{app:ham}. Equation~\eqref{eq:schrod} is the elastodynamic continuum form of the Schr\"odinger equation. Its discrete skew-symmetric counterpart has been recently used in energy-preserving staggered-grid solvers \cite{Leo}. Decomposing the Hamiltonian into velocity--stress blocks, we have
\begin{equation}
\begin{gathered}
\bH\bq=\begin{pmatrix}\mathbf 0&\bB\\ \bB^\dagger&\mathbf 0\end{pmatrix}
\begin{pmatrix}\mathbf v\\ \btau\end{pmatrix}
=\begin{pmatrix}\bB\btau\\ \bB^\dagger\mathbf v\end{pmatrix},\\
(\bB\btau)_i=\ii\,\partial_j[\Lam_{ijkl}\tau_{kl}],\qquad
(\bB^\dagger\mathbf v)_{ij}=\ii\,\Lam_{ijkl}\,\partial_l v_k.
\end{gathered}
\label{eq:Hblock}
\end{equation}
Because $\bLam$ sits inside the
spatial derivative in $\bB$ and outside it in $\bB^\dagger$, integration by parts in $\langle\mathbf v|\bB\btau\rangle$ moves the derivative from
the product $\Lam_{ijkl}\tau_{kl}$ onto $\mathbf v^*$ without differentiating
$\bLam$ itself. Thus, $\bB^\dagger$ is the adjoint of $\bB$ and $\bH$ is
Hermitian for any $\bLam(\mathbf x)$. This includes a $\bLam$ that is discontinuous at grain
boundaries where the derivative is understood in the weak sense and expresses traction continuity. The product $\bB\bB^\dagger$, with
$(\bB\bB^\dagger\mathbf u)_i=-\partial_j[C_{ijkl}\partial_l u_k]$, is the operator of the
displacement equation of motion or $\rho\ddot{\mathbf u}=-\bB\bB^\dagger\mathbf u$. This product
connects the energy and displacement formulations through Eq.~\eqref{eq:equiv}.

The Green's function of Eq.~\eqref{eq:schrod} is the resolvent
$\boldsymbol{\mathcal G}_\omega=(\omega\bI+\ii\varepsilon\bI-\bH)^{-1}$, where $\bI$ is
the $9\times9$ identity. The term \textit{resolvent} refers to the Green's function of a
governing equation that is first order in time. Here and below $\omega$ carries the
infinitesimal $+\ii\varepsilon$. Inverting $\omega\bI-\bH$ blockwise with
Eq.~\eqref{eq:Hblock} gives
\begin{equation}
\boldsymbol{\mathcal G}_\omega=
\begin{pmatrix}\boldsymbol{\mathcal G}_{vv}&\boldsymbol{\mathcal G}_{v\tau}\\
\boldsymbol{\mathcal G}_{\tau v}&\boldsymbol{\mathcal G}_{\tau\tau}\end{pmatrix}
=\begin{pmatrix}\omega\,\bG_\omega&\bG_\omega\bB\\
\bB^\dagger\bG_\omega&\omega^{-1}\left(\bI+\bB^\dagger\bG_\omega\bB\right)\end{pmatrix},
\label{eq:Gblocks}
\end{equation}
with $\bG_\omega=(\omega^2\bI-\bB\bB^\dagger)^{-1}$ and, in each block, the identity of
that block's dimension. In the block labels $vv$, $v\tau$, $\tau v$ and $\tau\tau$, the
first index denotes the response and the second the source. The upper-left $3\times3$
block is the velocity response to a body force, which enters the velocity rows of
Eq.~\eqref{eq:schrod}. The lower-left $6\times3$ block is the stress response to the same
force. The two right-hand blocks are the responses to a source in the stress equation. Because $\bB\bB^\dagger$ is the operator of the displacement equation of motion,
\begin{equation}
\boldsymbol{\mathcal G}_{vv}=\omega\,\bG_\omega
\label{eq:equiv}
\end{equation}
is $\omega$ times the displacement Green's dyadic $\bG_\omega$ of Weaver \cite{Weaver}
[his Eq.~(3.2)]. The factor $\omega$ reflects that velocity is the time
derivative of displacement. The two formulations therefore describe the same elastodynamic field in
every realization.

\subsection{Cubic crystallites}
\label{sec:cubic}

We consider polycrystals that are macroscopically isotropic on average while locally they consist of a space-filling grain structure. The volume within a particular grain is homogeneous and anisotropic in stiffness. The stiffness carries the orientation dependence of the crystal axes within the volume of the grain. For brevity, we focus on grains that have a locally cubic crystallite structure following Weaver~\cite{Weaver}. 

In what follows, non-scalar quantities are set in bold when written without indices. Fourth-rank tensors are contracted as $(\mathbf A\!:\!\mathbf B)_{ijkl}=A_{ijmn}B_{mnkl}$ and matrix products are $(\mathbf C\mathbf D)_{ik}=C_{ij}D_{jk}$ and $(\mathbf C\mathbf x)_i=C_{ij}x_j$. In crystal axes a cubic stiffness has three distinct eigenvalues on symmetric second-rank tensors. One acts on the dilatation (dimension 1), one on the two diagonal deviators (dimension 2), and one on the three shears (dimension 3). Their projectors are $\bP_1=\tfrac13\delta_{ij}\delta_{kl}$, $\bP_2=\delta_{ijkl}-\bP_1$ and $\bP_3=\tfrac12(\delta_{ik}\delta_{jl}+\delta_{il}\delta_{jk})-\delta_{ijkl}$, where $\delta_{ijkl}=1$ if all four indices are equal and $0$ otherwise. They are orthogonal and idempotent,
\begin{equation}
\begin{gathered}
\bP_1\!:\!\bP_1=\bP_1,\qquad \bP_2\!:\!\bP_2=\bP_2,\qquad \bP_3\!:\!\bP_3=\bP_3,\\
\bP_1\!:\!\bP_2=\bP_1\!:\!\bP_3=\bP_2\!:\!\bP_3=\mathbf 0.
\end{gathered}
\end{equation}
Their sum $\bP_1+\bP_2+\bP_3=(\delta_{ik}\delta_{jl}+\delta_{il}\delta_{jk})/2$ is the fourth-rank identity. With this convention an isotropic tensor with shear modulus $\mu$ has eigenvalue $2\mu$ on the deviatoric subspace, which is the origin of the factors of two below. This is the representation $(3\kappa,2\mu,2\mu')$ that Walpole introduced for tensors of cubic symmetry \cite{Walpole}. Then
\begin{equation}
\bC=(c_{11}+2c_{12})\bP_1+(c_{11}-c_{12})\bP_2+2c_{44}\bP_3,
\end{equation}
while its square root is $\bLam=\sqrt{3K_b}\,\bP_1+b\bP_2+c\bP_3$ with
\begin{equation}
K_b=\tfrac13(c_{11}+2c_{12}),\qquad b=\sqrt{c_{11}-c_{12}},\qquad c=\sqrt{2c_{44}} ,\label{eq:eigs}
\end{equation}
and $K_b$ being the bulk modulus. The difference $\nuL=b-c=\sqrt{c_{11}-c_{12}}-\sqrt{2c_{44}}$ is analogous to the anisotropy $\nu=c_{11}-c_{12}-2c_{44}$ that appears in the displacement formulation. Both vanish when the cubic crystal is elastically isotropic, e.g., tungsten. The square root of a rotated stiffness tensor is the rotated square root, so $\bLam$ follows the crystal axes exactly as $\bC$ does. The fluctuation $\bchi=\bLam-\avg{\bLam}$ therefore has the same orientation statistics as the stiffness fluctuation in the displacement theory. Here and throughout, $\avg{\cdot}$ denotes the ensemble average over realizations of the
polycrystal, which for a statistically homogeneous and ergodic microstructure equals the
volume average over a large sample. Because grain orientations are assumed to be uniformly
distributed and independent of grain geometry, the average of a quantity at one point
reduces to an orientation average. An average over two points factors into an orientation
average weighted by the probability that the points lie in the same grain,
Eq.~\eqref{eq:cov}. Averages over more points are sums over the ways the points can be shared among grains
(Section~\ref{sec:diagrams}). Therefore, the eighth-rank covariance tensor and the inner products $L(\theta)$, $M(\theta)$, $N(\theta)$ of Weaver \cite{Weaver} are unchanged, with $\nu$ simply replaced by $\nuL$.

The mean root stiffness $\bLam^\circ=\avg{\bLam}$ is isotropic with shear eigenvalue $2m=(2b+3c)/5=(2\sqrt{c_{11}-c_{12}}+3\sqrt{2c_{44}})/5$, so that
\begin{equation}
\bLam^\circ = \sqrt{3K_b}\,\bP_1 + 2m\,(\bP_2+\bP_3) = \lambda_\Lambda\,\delta_{ij}\delta_{kl} + m\,(\delta_{ik}\delta_{jl}+\delta_{il}\delta_{jk}),
\label{eq:Lam0}
\end{equation}
where $\lambda_\Lambda = \tfrac13(\sqrt{3K_b}-2m)$. The reference medium of the scattering theory, which we call the bare medium, is $\bCb=\bLam^\circ\!:\!\bLam^\circ$, with moduli
\begin{equation}
\Cb_{44}=\tfrac{1}{2}\left(\tfrac{2}{5}b+\tfrac{3}{5}c\right)^2 = \tfrac{1}{2}\left(\tfrac{2}{5}\sqrt{c_{11}-c_{12}} + \tfrac{3}{5}\sqrt{2c_{44}}\right)^2,~ \Cb_{11}=K_b+\tfrac43\,\Cb_{44}.
\label{eq:bare}
\end{equation}
Only its shear modulus is new because the bulk modulus $K_b$ of a cubic crystal is also that of the polycrystal. We are not aware of an earlier use of this shear modulus. The general form of a power mean of order $r$ of two values $\lambda_1$ and $\lambda_2$ with weights $w_1$ and $w_2$ is $\left(w_1\lambda_1^r + w_2\lambda_2^r\right)^{1/r}$. The two shear eigenvalues of the cubic stiffness are $\lambda_1=c_{11}-c_{12}$ and $\lambda_2=2c_{44}$, with weights $2/5$ and $3/5$ from the dimensions of the eigenspaces. The shear modulus is always half the eigenvalue, hence the factors of $1/2$ appear in the following. Accordingly, the bare shear modulus of Eq.~\eqref{eq:bare} is the power mean of order $1/2$. The classical Voigt $\Co_{44}=\tfrac{1}{2}[\tfrac{2}{5}(c_{11}-c_{12}) + \tfrac{3}{5}(2c_{44})]$ and Reuss averages $\tfrac{1}{2}\left[\tfrac{2}{5}(c_{11}-c_{12})^{-1} + \tfrac{3}{5}(2c_{44})^{-1}\right]^{-1}$ are the power means of order $+1$ and $-1$, respectively while the geometric mean (order $0$) of Aleksandrov \cite{Aleksandrov} is $\tfrac{1}{2}(c_{11}-c_{12})^{2/5}(2c_{44})^{3/5}$. The power-mean inequality guarantees the ordering Reuss $\le$ Aleksandrov $\le$ bare $\le$ Voigt, with equality at isotropy. The self-consistent modulus of Section~\ref{sec:sc} does not have a simple power-mean form and lies between the bare and Aleksandrov values for every material in Table~\ref{tab:const}. 

Three important identities involving the moduli and their fluctuations are
\begin{align}
\bLam^\circ\!:\!\bchi&=2m\,\bchi,\label{eq:traceless} \\
\bC-\bCb&=4m\,\bchi+\bchi\!:\!\bchi, \label{eq:Cexp}\\
\Co_{44}-\Cb_{44}&=\tfrac{3}{25}\nuL^2,\qquad \Co_{11}-\Cb_{11}=\tfrac{4}{25}\nuL^2 ,\label{eq:gap}
\end{align}
where $\bCo$ denotes the Voigt average. The first identity is obtained by recognizing that $\bchi$ is traceless ($\bP_1\!:\!\bchi=\mathbf 0$) and therefore lies entirely in the deviatoric subspace where $\bLam^\circ$ acts as multiplication by the single eigenvalue $2m$, i.e., the fourth-rank contraction reduces to scalar multiplication. The second follows from expanding $\bC=\bLam\!:\!\bLam=(\bLam^\circ+\bchi)\!:\!(\bLam^\circ+\bchi)$ and applying the first identity to the two cross terms. The third follows from averaging the second over orientations, noting that $\bCo=\avg{\bC}=\avg{\bLam\!:\!\bLam}$ is the Voigt average while $\bCb=\bLam^\circ\!:\!\bLam^\circ$ is a constant so $\avg{\bCb}=\bCb$. The term linear in $\bchi$ vanishes since $\avg{\bchi}=\mathbf 0$. The quadratic term requires $\avg{\bchi\!:\!\bchi}$, which is evaluated at a single spatial point. In~\ref{app:ham}, the two-point covariance is $\avg{\chi_{ijmn}(\mathbf x)\chi_{mnkl}(\mathbf x')}=\avg{\chi_{ijmn}\chi_{mnkl}}\,W(\mathbf x-\mathbf x')$. At $\mathbf x=\mathbf x'$ the spatial dependence drops out since $W(0)=1$, leaving $\avg{\bchi\!:\!\bchi}=\avg{\chi_{ijmn}\chi_{mnkl}}$, which is evaluated using Eq.~\eqref{eq:covprod} with the appropriate index contractions. The left sides of Eq.~\eqref{eq:gap} are always positive so the bare medium is softer than the Voigt average. 

The term $4m\bchi$ in Eq.~\eqref{eq:Cexp} plays the role that the stiffness fluctuation plays in the displacement formulation. Because $\bchi$ is proportional to $\nuL$ [Eq.~\eqref{eq:chi}], this term is proportional to the effective anisotropy
\begin{equation}
\nub=4m\,\nuL.
\end{equation}
Its square is $\nub^{\,2}=16m^2\nuL^2=8\,\Cb_{44}\,\nuL^2$. With this effective anisotropy the reduced dispersion relation of the energy formulation (Section~\ref{sec:closed}) takes the same form as the displacement relation with $\nu\to\nub$ and Voigt speeds replaced by bare speeds. 

The expansion parameter of the Dyson series is
$\nuL/2m$ ($=\nub/4\Cb_{44}$) in the energy formulation and $\nu/2\Co_{44}$ in the
displacement formulation. Their ratio depends only on the Zener ratio $A$ and
equals $(2+3A)/[(1+\sqrt{A})(2+3\sqrt{A})]$.
It is $1/2$ at weak anisotropy ($A\to1$), stays below $2/3$ for
$0.05\lesssim A\lesssim 9.7$ and tends to $1$ at extreme anisotropy. Every material in Section~\ref{sec:fe}
except SrMgSn lies in that range.

The identities of Eqs.~\eqref{eq:traceless}--\eqref{eq:gap} are the basis of the main
results to come. Identity~\eqref{eq:Cexp} is the exact expansion of the stiffness in
powers of $\bchi$. The Bourret approximation of Section~\ref{sec:Bourret} keeps its linear
term as the scattering vertex and the mean of its quadratic term as a local (zero-range) term, which arises from the instantaneous part $\bI/\omega$ of the stress resolvent and, by
Eq.~\eqref{eq:gap}, raises the bare moduli to the Voigt moduli. The fluctuating part of $\bchi\!:\!\bchi$ is not captured by the Bourret approximation and
enters the self-energy at third order through terms with three factors of $\bchi$
(Section~\ref{sec:sc}). The full
dispersion relation of Section~\ref{sec:closed} additionally resums the stress-sector
self-energy that the reduced relation truncates. The identity in
Eq.~\eqref{eq:traceless} reduces every internal fourth-rank contraction to scalar
multiplication, which is why all four blocks of the self-energy share a single kernel and
the nine-component determinant collapses (\ref{app:full}).

\begin{table}[t]
\centering
\caption{Single-crystal constants and derived constants of the two formulations. Moduli in GPa. The self-consistent shear modulus is the root of Eq.~\eqref{eq:KT}.}
\label{tab:const}
\begin{tabular}{lrrr}
\toprule
 & Al & Fe & Li\\
\midrule
$c_{11}$ & 103.4 & 219.2 & 13.40\\
$c_{12}$ & 57.1 & 136.8 & 11.30\\
$c_{44}$ & 28.6 & 109.2 & 9.60\\
Zener ratio $A=2c_{44}/(c_{11}-c_{12})$ & 1.24 & 2.65 & 9.14\\
$\nu$ & $-10.90$ & $-136.00$ & $-17.10$\\
$\nub$ & $-11.02$ & $-142.50$ & $-18.82$\\
Expansion parameter $\nuL/2m$ & $-0.105$ & $-0.456$ & $-0.914$\\
Expansion parameter $\nu/2\Co_{44}$ & $-0.206$ & $-0.829$ & $-1.383$\\
Shear modulus, Voigt $\Co_{44}$ & 26.42 & 82.00 & 6.18\\
Shear modulus, bare $\Cb_{44}$ & 26.35 & 78.10 & 5.15\\
Shear modulus, self-consistent & 26.29 & 74.64 & 4.32\\
Shear modulus, Aleksandrov & 26.28 & 73.94 & 3.96\\
Shear modulus, Reuss & 26.14 & 65.78 & 2.26\\
\bottomrule
\end{tabular}
\end{table}

\section{Mean response in the Bourret approximation}
\label{sec:Bourret}

This section derives the mean response of the polycrystal in the lowest-order, or
Bourret, approximation of the energy formulation. The Hamiltonian is split into a
homogeneous part and a perturbation, the Dyson equation is truncated at second order in
the fluctuation, and the nine-component problem is reduced to an equation for the
velocity alone. The result is a reduced dispersion relation with the form of the
standard displacement relation, which shows what the energy formulation changes and what
it keeps. Section~\ref{sec:compare} then compares how the multiple-scattering series is
built in the two formulations.

The Hamiltonian of the polycrystal is split as $\bH(\mathbf x)=\bH^\circ+\bV(\mathbf x)$,
where $\bH^\circ$ is the Hamiltonian of the homogeneous bare medium
$\bLam^\circ\!:\!\bLam^\circ$ and $\bV(\mathbf x)$ is the perturbation, which is linear in
$\bchi$ and of first order in the spatial gradient (\ref{app:ham}). Only $\bV$ depends on
position and the argument $\mathbf x$ is implied from here on. The bare propagator is the
resolvent $\boldsymbol{\mathcal G}^\circ=(\omega\bI-\bH^\circ)^{-1}$ of the homogeneous
medium. As operators, the mean resolvent obeys the Dyson equation
$\avg{\boldsymbol{\mathcal G}}=(\omega\bI-\bH^\circ-\bsM)^{-1}$ and the Bourret
approximation takes the mass operator, or self-energy, to be
$\bsM\approx\avg{\bV\boldsymbol{\mathcal G}^\circ\bV}$. In real space these products are
convolutions. Because the polycrystal is statistically homogeneous,
$\avg{\boldsymbol{\mathcal G}}$ and $\bsM$ depend only on $\mathbf x-\mathbf x'$, so in
Fourier ($\mathbf p$) space they are $9\times9$ matrices at each $\mathbf p$ and the Dyson
equation is an algebraic inversion. The perturbation $\bV$ itself couples different wave
vectors, so $\bsM(\mathbf p)$ remains an integral over the intermediate wave vector,
Eqs.~\eqref{eq:conv1}--\eqref{eq:conv3}. The matrix $\bH^\circ(\mathbf p)$ is Hermitian with eigenvalues $\pm\bar c_Lp$ (each once), $\pm\bar c_Tp$
(each twice, for the two transverse polarizations) and $0$ (three times), where
$\bar c_L^{\,2}=\Cb_{11}/\rho$ and $\bar c_T^{\,2}=\Cb_{44}/\rho$ are set by the bare moduli
of Eq.~\eqref{eq:bare}. The zero modes are non-propagating stresses that do not satisfy the
strain compatibility conditions \cite{KubeNorris} and are invisible in the displacement
formulation. Each propagating mode contributes to $\boldsymbol{\mathcal G}^\circ$ a simple
pole $1/(\omega\mp\bar c\,p)$ and the zero modes contribute a pole $1/\omega$. The matrix
$\bH^\circ(\mathbf p)$, its eigenvectors, the matrix elements of $\bV$ and the four blocks
of $\bsM$ are written out in~\ref{app:ham}.

To compare with the displacement formulation of Stanke and Kino \cite{StankeKino} and Weaver \cite{Weaver}, we reduce the nine-component Dyson
equation to an equation for the velocity alone. Let
$\bar{\mathbf g}=(\omega^2\bI-\bB^\circ\bB^{\circ\dagger})^{-1}$ be the bare displacement
propagator, i.e., the displacement Green's dyadic of the bare medium. The blocks of the bare
resolvent are
\begin{equation}
\boldsymbol{\mathcal G}^\circ_{vv}=\omega\,\bar{\mathbf g},\qquad
\boldsymbol{\mathcal G}^\circ_{v\tau}=\bar{\mathbf g}\,\bB^\circ,\qquad
\boldsymbol{\mathcal G}^\circ_{\tau\tau}=\frac{1}{\omega}\left(\bI+\bB^{\circ\dagger}\bar{\mathbf g}\,\bB^\circ\right).
\label{eq:G0blocks}
\end{equation}
The term $\bI/\omega$ in $\boldsymbol{\mathcal G}^\circ_{\tau\tau}$ does not depend on
$\mathbf p$, so it is local in space.

Eliminating the stress components from $\omega\bI-\bH^\circ-\bsM$ gives the velocity
block of the mean resolvent as the inverse of a $3\times3$ Schur complement,
\begin{equation}
\avg{\boldsymbol{\mathcal G}}_{vv}^{-1}=\omega-\bsM_{vv}
-(\bB^\circ+\bsM_{v\tau})(\omega-\bsM_{\tau\tau})^{-1}(\bB^{\circ\dagger}+\bsM_{\tau v}).
\end{equation}
Because $\bsM$ is of second order in $\bchi$, we expand
$(\omega-\bsM_{\tau\tau})^{-1}\approx\omega^{-1}(\bI+\bsM_{\tau\tau}/\omega)$ and discard
products of $\bsM$, which are of fourth order. Multiplying by $\omega$ gives
\begin{equation}
\omega\,\avg{\boldsymbol{\mathcal G}}_{vv}^{-1}\approx\omega^2-\bB^\circ\bB^{\circ\dagger}-\bsigma,
\label{eq:Gvvinv}
\end{equation}
where
\begin{equation}
\bsigma=\omega\bsM_{vv}+\bB^\circ\bsM_{\tau v}+\bsM_{v\tau}\bB^{\circ\dagger}
+\frac{1}{\omega}\bB^\circ\bsM_{\tau\tau}\bB^{\circ\dagger}.
\label{eq:sigmadef}
\end{equation}
By Eq.~\eqref{eq:equiv} the left side of Eq.~\eqref{eq:Gvvinv} is the inverse of the mean
displacement Green's dyadic so $\bsigma$ is the self-energy of the displacement equation. To evaluate it, write $\bLam=\bLam^\circ+\bchi$ in Eq.~\eqref{eq:Hblock}, so that
$\bB=\bB^\circ+\bB^1$ and $\bH=\bH^\circ+\bV$ with
\begin{equation}
\begin{aligned}
\bH^\circ&=\begin{pmatrix}\mathbf 0&\bB^\circ\\ \bB^{\circ\dagger}&\mathbf 0\end{pmatrix}, &
\bV&=\begin{pmatrix}\mathbf 0&\bB^1\\ \bB^{1\dagger}&\mathbf 0\end{pmatrix},\\
(\bH^\circ\bq)_{v_i}&=(\bB^\circ\btau)_i=\ii\,\Lam^\circ_{ijkl}\,\partial_j\tau_{kl}, &
(\bH^\circ\bq)_{\tau_{ij}}&=(\bB^{\circ\dagger}\mathbf v)_{ij}=\ii\,\Lam^\circ_{ijkl}\,\partial_l v_k,\\
(\bV\bq)_{v_i}&=(\bB^1\btau)_i=\ii\,\partial_j[\chi_{ijkl}\tau_{kl}], &
(\bV\bq)_{\tau_{ij}}&=(\bB^{1\dagger}\mathbf v)_{ij}=\ii\,\chi_{ijkl}\,\partial_l v_k .
\end{aligned}
\label{eq:H0V}
\end{equation}
Because $\bLam^\circ$ is constant it passes through the derivative in $\bB^\circ$, whereas
$\bchi(\mathbf x)$ stays inside it in $\bB^1$. The adjoints follow by the same integration
by parts as in Section~\ref{sec:gov}. Since $\bV$ has only off-diagonal blocks, each block of
$\bsM=\avg{\bV\boldsymbol{\mathcal G}^\circ\bV}$ contains a single block of the bare
resolvent,
\begin{equation}
\begin{aligned}
\bsM_{vv}&=\avg{\bB^1\boldsymbol{\mathcal G}^\circ_{\tau\tau}\bB^{1\dagger}},&
\bsM_{v\tau}&=\avg{\bB^1\boldsymbol{\mathcal G}^\circ_{\tau v}\bB^1},\\
\bsM_{\tau v}&=\avg{\bB^{1\dagger}\boldsymbol{\mathcal G}^\circ_{v\tau}\bB^{1\dagger}},&
\bsM_{\tau\tau}&=\avg{\bB^{1\dagger}\boldsymbol{\mathcal G}^\circ_{vv}\bB^1}.
\label{eq:Mblocks}
\end{aligned}
\end{equation}
Inserting the bare blocks of Eq.~\eqref{eq:G0blocks} gives
\begin{equation}
\begin{aligned}
\omega\bsM_{vv}&=\avg{\bB^1\bB^{1\dagger}}+\avg{\bB^1\bB^{\circ\dagger}\bar{\mathbf g}\,\bB^\circ\bB^{1\dagger}}, &
\bB^\circ\bsM_{\tau v}&=\avg{\bB^\circ\bB^{1\dagger}\bar{\mathbf g}\,\bB^\circ\bB^{1\dagger}},\\
\bsM_{v\tau}\bB^{\circ\dagger}&=\avg{\bB^1\bB^{\circ\dagger}\bar{\mathbf g}\,\bB^1\bB^{\circ\dagger}}, &
\tfrac{1}{\omega}\bB^\circ\bsM_{\tau\tau}\bB^{\circ\dagger}&=\avg{\bB^\circ\bB^{1\dagger}\bar{\mathbf g}\,\bB^1\bB^{\circ\dagger}},
\end{aligned}
\label{eq:Mexplicit}
\end{equation}
where $\bB^\circ$ is deterministic and has been moved inside the averages. The first term
of $\omega\bsM_{vv}$ comes from the identity in $\boldsymbol{\mathcal G}^\circ_{\tau\tau}$.
The remaining four terms are the four products in the expansion of a square so the sum
of Eq.~\eqref{eq:sigmadef} is
\begin{equation}
\bsigma=\avg{\bB^1\bB^{1\dagger}}
+\avg{(\bB^\circ\bB^{1\dagger}+\bB^1\bB^{\circ\dagger})\,\bar{\mathbf g}\,
(\bB^\circ\bB^{1\dagger}+\bB^1\bB^{\circ\dagger})}.
\label{eq:sigma2}
\end{equation}
In index form, with the covariance of Eq.~\eqref{eq:cov},
\begin{equation}
\sigma_{i\alpha}(\mathbf p)=p_jp_\beta\avg{\chi_{ijkl}\chi_{kl\alpha\beta}}
+16m^2\,p_jp_\beta\int\dd^3s\,\tilde W(\mathbf p-\mathbf s)\,\Xi^{\gamma\delta\alpha\beta}_{ijkl}\,s_ls_\delta\,\bar g_{k\gamma}(\mathbf s),
\label{eq:sigmaindex}
\end{equation}
which is the Bourret self-energy of the displacement formulation with
$\nu^2\to16m^2\nuL^2=\nub^{\,2}$ and the bare propagator plus the local term of
Eq.~\eqref{eq:covprod}.

Equations~\eqref{eq:sigma2} and~\eqref{eq:sigmaindex} have a direct reading in the
displacement formulation. Since
$\bB\bB^\dagger$ is the stiffness-weighted Laplacian, the operator identity
$\bB\bB^\dagger-\bB^\circ\bB^{\circ\dagger}
=(\bB^\circ\bB^{1\dagger}+\bB^1\bB^{\circ\dagger})+\bB^1\bB^{1\dagger}$
is Eq.~\eqref{eq:Cexp} in operator form, in which the first group carries $4m\bchi$ and
the second carries $\bchi\!:\!\bchi$. The first term of Eq.~\eqref{eq:sigma2} is the mean
of $\bchi\!:\!\bchi$, which is local and, by Eq.~\eqref{eq:gap}, raises the bare speeds to
the Voigt speeds. The second term is the Bourret self-energy of the displacement equation with the bare
propagator $\bar{\mathbf g}$ and with vertex $4m\bchi$, which is the standard vertex with
$\nu\to\nub$, since $16m^2\nuL^2=\nub^{\,2}$ in Eq.~\eqref{eq:sigmaindex}. For a plane wave of polarization $P$ the result is the
\emph{reduced relation}
\begin{equation}
\omega^2-p^2c_P^2+\bar\sigma_P(p)=0,\qquad P=L,T,
\label{eq:reduced}
\end{equation}
where $c_P$ are the Voigt speeds and $\bar\sigma_P$ is the standard Bourret self-energy
evaluated with $\nub$ and with the bare speeds in its propagators. It is minus the non-local part of $\bsigma$ in Eq.~\eqref{eq:sigma2}, projected on the polarization $P$.

The reduced relation is, therefore, the energy formulation written in the form of the
displacement formulation and not a relation shared by both. The displacement relation of
Section~\ref{sec:closed} carries $\nu$ and the Voigt speeds throughout, whereas
Eq.~\eqref{eq:reduced} carries the Voigt speeds outside the self-energy and $\nub$ and the
bare speeds inside it. The closed forms and asymptotes available for the displacement
formulation apply to it once these replacements are made (Sections~\ref{sec:closed}
and~\ref{sec:asym}). In other words, the Bourret approximation of the energy formulation
is a smoothing expansion of the displacement equation about the bare medium
$\bLam^\circ\!:\!\bLam^\circ$, with the stiffness expanded exactly by
Eq.~\eqref{eq:Cexp}. The advantage of the energy formulation over the displacement
formulation comes from this choice of reference medium and expansion variable. The reduced
relation of Eq.~\eqref{eq:reduced} is itself an approximation within the energy
formulation. It discards the products of $\bsM$ dropped in Eq.~\eqref{eq:Gvvinv}, which
are of fourth order in $\bchi$. The full nine-component relation of
Section~\ref{sec:closed} restores them through the factor $Q/(1+gQ)$ and the difference
matters at strong anisotropy (Section~\ref{sec:sc}). Section~\ref{sec:compare} compares
the two constructions in more detail.

\subsection{Comparison of the two constructions}
\label{sec:compare}

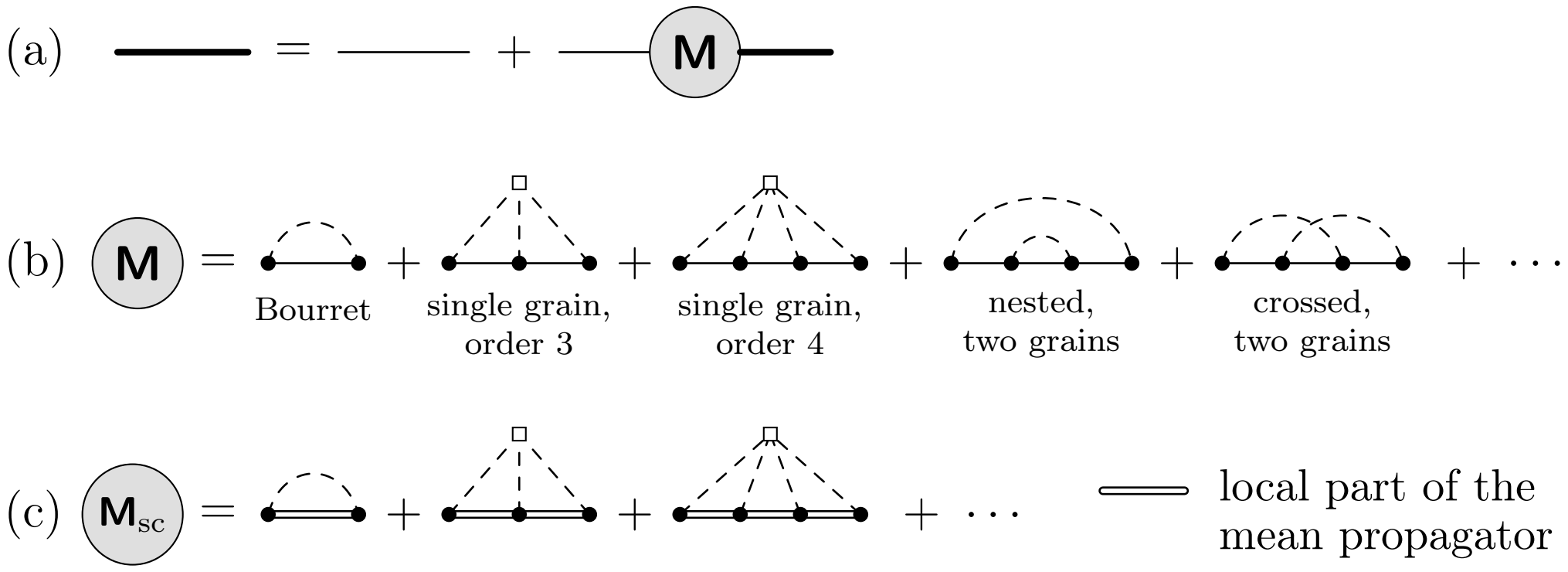
\begin{figure}[t]
\centering
\begin{tikzpicture}[scale=0.86,line cap=round,
  v/.style={circle,fill=black,inner sep=1.3pt},
  bare/.style={line width=0.5pt},
  full/.style={line width=1.6pt},
  loc/.style={double,double distance=1.1pt,line width=0.5pt},
  cor/.style={dashed,line width=0.5pt},
  hub/.style={rectangle,draw,fill=white,inner sep=1.6pt}]
\node[anchor=west] at (-1.3,0) {(a)};
\draw[full] (0,0)--(1.3,0);
\node at (1.75,0) {$=$};
\draw[bare] (2.2,0)--(3.5,0);
\node at (3.95,0) {$+$};
\draw[bare] (4.4,0)--(5.3,0);
\draw[fill=gray!25] (5.75,0) circle (0.45); \node at (5.75,0) {$\bsM$};
\draw[full] (6.2,0)--(7.1,0);
\begin{scope}[yshift=-2.1cm]
\node[anchor=west] at (-1.3,0) {(b)};
\draw[fill=gray!25] (0.2,0) circle (0.45); \node at (0.2,0) {$\bsM$};
\node at (1.0,0) {$=$};
\begin{scope}[xshift=1.5cm]
\draw[bare] (0,0)--(0.9,0); \draw[cor] (0,0) to[out=75,in=105,looseness=1.6] (0.9,0);
\node[v] at (0,0) {}; \node[v] at (0.9,0) {};
\node[font=\scriptsize] at (0.45,-0.45) {Bourret};
\end{scope}
\node at (2.85,0) {$+$};
\begin{scope}[xshift=3.3cm]
\draw[bare] (0,0)--(1.4,0);
\node[hub] (h) at (0.7,0.8) {};
\foreach \x in {0,0.7,1.4} {\draw[cor] (\x,0)--(h); \node[v] at (\x,0) {};}
\node[font=\scriptsize,align=center] at (0.7,-0.6) {single grain,\\order 3};
\end{scope}
\node at (5.15,0) {$+$};
\begin{scope}[xshift=5.6cm]
\draw[bare] (0,0)--(1.8,0);
\node[hub] (h) at (0.9,0.8) {};
\foreach \x in {0,0.6,1.2,1.8} {\draw[cor] (\x,0)--(h); \node[v] at (\x,0) {};}
\node[font=\scriptsize,align=center] at (0.9,-0.6) {single grain,\\order 4};
\end{scope}
\node at (7.85,0) {$+$};
\begin{scope}[xshift=8.3cm]
\draw[bare] (0,0)--(1.8,0);
\draw[cor] (0,0) to[out=80,in=100,looseness=1.25] (1.8,0);
\draw[cor] (0.6,0) to[out=75,in=105,looseness=1.6] (1.2,0);
\foreach \x in {0,0.6,1.2,1.8} {\node[v] at (\x,0) {};}
\node[font=\scriptsize,align=center] at (0.9,-0.6) {nested,\\two grains};
\end{scope}
\node at (10.55,0) {$+$};
\begin{scope}[xshift=11.0cm]
\draw[bare] (0,0)--(1.8,0);
\draw[cor] (0,0) to[out=75,in=105,looseness=1.4] (1.2,0);
\draw[cor] (0.6,0) to[out=75,in=105,looseness=1.4] (1.8,0);
\foreach \x in {0,0.6,1.2,1.8} {\node[v] at (\x,0) {};}
\node[font=\scriptsize,align=center] at (0.9,-0.6) {crossed,\\two grains};
\end{scope}
\node[anchor=west] at (13.05,0) {$+\ \cdots$};
\end{scope}
\begin{scope}[yshift=-4.6cm]
\node[anchor=west] at (-1.3,0) {(c)};
\draw[fill=gray!25] (0.15,0) circle (0.5); \node[font=\footnotesize] at (0.15,0) {$\bsM_{\mathrm{sc}}$};
\node at (1.0,0) {$=$};
\begin{scope}[xshift=1.5cm]
\draw[loc] (0,0)--(0.9,0); \draw[cor] (0,0) to[out=75,in=105,looseness=1.6] (0.9,0);
\node[v] at (0,0) {}; \node[v] at (0.9,0) {};
\end{scope}
\node at (2.85,0) {$+$};
\begin{scope}[xshift=3.3cm]
\draw[loc] (0,0)--(1.4,0);
\node[hub] (h) at (0.7,0.8) {};
\foreach \x in {0,0.7,1.4} {\draw[cor] (\x,0)--(h); \node[v] at (\x,0) {};}
\end{scope}
\node at (5.15,0) {$+$};
\begin{scope}[xshift=5.6cm]
\draw[loc] (0,0)--(1.8,0);
\node[hub] (h) at (0.9,0.8) {};
\foreach \x in {0,0.6,1.2,1.8} {\draw[cor] (\x,0)--(h); \node[v] at (\x,0) {};}
\end{scope}
\node[anchor=west] at (7.65,0) {$+\ \cdots$};
\node[anchor=west,font=\small] at (9.6,0.25) {\tikz[baseline=-0.5ex]{\draw[double,double distance=1.1pt,line width=0.5pt] (0,0)--(0.7,0);}\ \ local part of the};
\node[anchor=west,font=\small] at (9.6,-0.25) {\phantom{\tikz[baseline=-0.5ex]{\draw[double,double distance=1.1pt,line width=0.5pt] (0,0)--(0.7,0);}}\ \ mean propagator};
\end{scope}
\end{tikzpicture}
\caption{(a) Dyson equation for the mean propagator in terms of the reference propagator and the self-energy $\bsM$. (b) Self-energy through fourth order for a polycrystal. (c) The self-consistent single-grain sum of Eq.~\eqref{eq:cpa}, which contains all single-grain diagrams with each internal line replaced by the local part of the mean propagator. The symbols are \usebox{\symVertex}\;scattering vertex, \usebox{\symBare}\;reference propagator, \usebox{\symMean}\;mean propagator, \usebox{\symCorr}\;two vertices in one grain, \usebox{\symGrain}\;$n\ge3$ vertices in one grain, \usebox{\symLocal}\;local part of mean propagator.}
\label{fig:diagrams}
\end{figure}

Table~\ref{tab:compare} compares how the multiple-scattering series is built in the two formulations and Fig.~\ref{fig:diagrams} shows the corresponding diagrams. In the displacement formulation each vertex is the second-order operator $\partial_j\gamma_{ijkl}\partial_l$ and each internal line is a double gradient of the Green's dyadic so that the term of order $n$ contracts $n$ fourth-rank tensors through $2(n-1)$ derivatives of propagators. The difference between the two constructions matters beyond the Bourret level. At fourth order, the first order at
which the nested and crossed diagrams appear, the displacement formulation already
required the extensive tensor reductions carried out in Ref.~\cite{RoyKube}. We do not evaluate the fourth-order diagrams in the energy formulation here (see
Section~\ref{sec:fourth}), but its rules remove the derivatives of propagators that make that evaluation
laborious in the displacement formulation.

In the energy formulation the rules are those of a static Hermitian perturbation in quantum mechanics. A vertex is the operator $\bV$, linear in $\bchi$ and of first order in the gradient. A line is the resolvent $\boldsymbol{\mathcal G}^\circ$, which is of first order in the frequency. Forward and backward waves appear as separate simple poles and the non-propagating stress as a pole at zero frequency. The term of order $n$ is $\avg{\bV\boldsymbol{\mathcal G}^\circ \bV\cdots\boldsymbol{\mathcal G}^\circ \bV}$, with nothing differentiated. The Bourret approximation is the first diagram of Fig.~\ref{fig:diagrams}(b), which has two vertices in one grain joined by a single propagator. Higher-order diagrams are discussed in Section~\ref{sec:diagrams}.

\begin{table}[!htbp]
\centering
\caption{Construction of the multiple-scattering series in the two formulations (see also Fig.~\ref{fig:diagrams}).}
\label{tab:compare}
\small
\begin{tabular}{@{}p{0.28\textwidth}p{0.32\textwidth}p{0.32\textwidth}@{}}
\toprule
 & Displacement formulation & Energy formulation\\
\midrule
State vector & $u_1$, $u_2$, $u_3$ & $v_1$, $v_2$, $v_3$, $\tau_{1}$, $\tau_{2}$, $\tau_{3}$, $\tau_{4}$, $\tau_{5}$, $\tau_{6}$\\[4pt]
Fluctuating quantity & $\boldsymbol{\gamma}=\bC-\avg{\bC}$ & $\bchi=\bLam-\avg{\bLam}$\\[4pt]
Reference medium & Voigt average $\avg{\bC}$ & $\avg{\bLam}\!:\!\avg{\bLam}$\\[4pt]
Vertex & $\partial_j\gamma_{ijkl}\partial_l$, second-order in the gradient & $\bV$, linear in $\bchi$, first-order in the gradient\\[4pt]
Propagator & $\partial_k\partial_l\bG^0$ & $\boldsymbol{\mathcal G}^\circ=(\omega\bI-\bH^\circ)^{-1}$\\[4pt]
Singularities & $\omega^2=c^2p^2$ & simple poles at $\omega=\pm\bar cp$ and $\omega=0$\\[4pt]
Term of order $n$ & $n$ tensors $\boldsymbol\gamma$, $2(n{-}1)$ derivatives of propagators & $\avg{\bV\boldsymbol{\mathcal G}^\circ \bV\cdots\boldsymbol{\mathcal G}^\circ \bV}$\\[4pt]
Reference tensor in contractions & fourth-rank $\bCo$ & the scalar $2m$\\[4pt]
Bourret self-energy & one $3\times3$ tensor & four blocks from one kernel $\bX$\\[4pt]
Energy density & quadratic form with separate kinetic and strain parts & $\tfrac12|\bq|^2$\\
\bottomrule
\end{tabular}
\end{table}

For cubic crystallites the algebra simplifies further for three reasons. First, the square root of a cubic stiffness is cubic, so the covariance tensor and the angular polynomials of the standard theory are reused with $\nu$ replaced by $\nuL$. Second, because $\bchi$ is traceless and $\bLam^\circ$ is isotropic, $\bLam^\circ\!:\!\bchi=2m\bchi$, so every contraction of $\bLam^\circ$ with $\bchi$ inside a diagram reduces to multiplication by $2m$. Third, as a consequence, all four blocks of the Bourret self-energy are built from one fourth-rank kernel (\ref{app:ham}), the non-local self-energy has rank one in each polarization sector, and the nine-component determinant collapses to the scalar relations of Section~\ref{sec:closed} (\ref{app:full}).

The energy formulation has costs of its own. The state has nine components, three of which are non-propagating. The formulation also requires the tensor square root of the stiffness. For cubic crystallites that is the square root of three eigenvalues. For lower symmetries it is a numerical eigen-decomposition and $\bchi$ is then no longer purely deviatoric, so that $\bLam^\circ\!:\!\bchi$ involves two scalars in place of one. Whether the reduction to a single kernel survives in that case has not been examined.

\section{Closed-form dispersion relations}
\label{sec:closed}

Section~\ref{sec:Bourret} reduced the Bourret self-energy to the integral of
Eq.~\eqref{eq:sigmaindex}, which combines the orientation covariance $\bXi$, the spectral
density $\tilde W$ of the correlation function and one bare propagator. This section
evaluates that integral in closed form. Contracting $\bXi$ with the polarizations of the
incident and intermediate waves leaves a polynomial in $\mu^2$, where $\mu$ is the cosine
of the angle between $\mathbf p$ and $\mathbf s$, with the angular coefficients of
Weaver~\cite{Weaver}. The integral over $\mathbf s$ then requires only three moments of the
propagator against $\tilde W$ (\ref{app:full}). For the exponential correlation function
$W(r)=\exp(-r/\ell)$ these moments are elementary functions, which Huang, Rokhlin and
Lowe~\cite{HRLclosed} obtained in closed form. We write them in terms of two dimensionless wave numbers. The first is $x=k\ell$, where $k$ is the
complex effective wave number, that is, the value of $p$ at a root of the dispersion relation
(Section~\ref{sec:branches}). The second is $x_0=\omega\ell/c$, the reference wave number of the
intermediate wave, where $c$ is its speed in the reference medium. Stanke and Kino use the
effective grain diameter $\bar d=2\ell$, so their $x$ is twice ours~\cite{StankeKino}. Time
dependence is $\exp(-\ii\omega t)$.

\subsection{Elementary and channel functions}

With $\kappa(x_0)=x_0+\ii$, the closed forms of Huang, Rokhlin and Lowe \cite{HRLclosed} are
\begin{align}
P(x;x_0)&=\frac{x_0^2}{x^2-\kappa^2},\qquad \Theta(x;x_0)=\artanh\frac{x}{\kappa},\\
F_1(x;x_0)&=1+\frac{\ii\,(x_0-\ii)}{x^2}-\frac{\ii\,(x^2+x_0^2+1)}{x^3}\,\Theta,\\
F_2(x;x_0)&=1+\frac{\ii}{2x_0}+\frac{\ii\,(5x_0^2-6\ii x_0+3)}{3x_0x^2}
+\frac{\ii\left[(1+x_0^2)^2-\ii x_0(2+x_0^2)\right]}{2x_0x^4}\nonumber\\
&\quad-\frac{\ii\,(x^2+x_0^2+1)^3}{2x_0^2x^5}\,\Theta+\frac{(1+x^2)^3}{2x_0^2x^5}\arctan x ,
\end{align}
with the branch $\Theta=\tfrac12[\mathrm{Ln}(\kappa+x)-\mathrm{Ln}(\kappa-x)]$,
$\mathrm{Ln}\,z=\ln(-\ii z)+\ii\pi/2$. The first argument is the effective wave number of the incident wave. The second is the
reference wave number of the intermediate wave, which is the wave scattered at the first
vertex of the Bourret diagram and propagating in the reference medium to the second [the internal line of Fig.~\ref{fig:diagrams}(b)]. The pole term $P$ is
common to all three angular moments of \ref{app:full} and carries the propagating
intermediate wave. The functions $F_1$ and $F_2$ are the remaining parts of the higher moments.
Weighting the moments by the angular polynomials $(9,6,1)$, $(15,6,-1)$ and $(24,3,1)$
gives three channel functions,
\begin{equation}
\begin{aligned}
\cA(x;x_0)&=16P+9+6F_1+F_2,\\
\cB(x;x_0)&=20P+15+6F_1-F_2,\\
\cC(x;x_0)&=28P+24+3F_1+F_2,
\end{aligned}
\end{equation}
for $L\to L$, $L\leftrightarrow T$ and $T\to T$ scattering respectively, with $P$, $F_1$
and $F_2$ evaluated at the same $(x;x_0)$. Because $P$
enters every moment equally, its coefficient in each channel is the sum of the polynomial
coefficients.

\subsection{Displacement formulation}

With Voigt moduli and reference wave numbers $x_{0L}$, $x_{0T}$,
\begin{align}
x_L^2-x_{0L}^2&=\frac{\nu^2}{525\,\Co_{11}}\,x_L^2\left[\frac{\cA(x_L;x_{0L})}{\Co_{11}}+\frac{\cB(x_L;x_{0T})}{\Co_{44}}\right],\label{eq:dL}\\
x_T^2-x_{0T}^2&=\frac{\nu^2}{1050\,\Co_{44}}\,x_T^2\left[\frac{\cB(x_T;x_{0L})}{\Co_{11}}+\frac{\cC(x_T;x_{0T})}{\Co_{44}}\right].\label{eq:dT}
\end{align}
These are the equations of Stanke and Kino \cite{StankeKino}, Weaver \cite{Weaver} and Roy and Kube \cite{RoyKube} in the Bourret approximation. When Eqs.~\eqref{eq:dL}--\eqref{eq:dT} are rewritten in Stanke and Kino's variables the $\arctan x$ terms of the two channels cancel, leaving their two arctangents. The comparison reveals four misprints in their published shear equation, listed in~\ref{app:SK}.

\subsection{Energy formulation}

Let $\bar x_{0L}=\omega\ell/\bar c_L$, $\bar x_{0T}=\omega\ell/\bar c_T$ and define the dimensionless scattering functions
\begin{equation}
\begin{aligned}
Q_L(x)&=\frac{\nuL^2}{525}\left[\frac{\cA(x;\bar x_{0L})}{\Cb_{11}}+\frac{\cB(x;\bar x_{0T})}{\Cb_{44}}\right],\\
Q_T(x)&=\frac{\nuL^2}{525}\left[\frac{\cB(x;\bar x_{0L})}{\Cb_{11}}+\frac{\cC(x;\bar x_{0T})}{\Cb_{44}}\right].
\end{aligned}
\label{eq:Q}
\end{equation}
The reduced relation \eqref{eq:reduced} is
\begin{equation}
x_L^2-x_{0L}^2=\frac{8\,\Cb_{44}}{\Co_{11}}\,x_L^2\,Q_L,\qquad x_T^2-x_{0T}^2=\frac{4\,\Cb_{44}}{\Co_{44}}\,x_T^2\,Q_T ,
\label{eq:red}
\end{equation}
with the Voigt wave numbers on the left. For the full relation, take $\mathbf p$ along $z$. The nine-component problem separates into a longitudinal sector ($v_z$ and two stress components) and transverse sectors ($v_x$, $\tau_{xz}$). In each sector every block of $\bsM$ is proportional to the same function $Q$ (\ref{app:full}) and the determinant collapses to
\begin{equation}
x_L^2-x_{0L}^2=\frac{8\,\Cb_{44}}{\Co_{11}}\,x_L^2\,\frac{Q_L}{1+\tfrac32Q_L},\qquad
x_T^2-x_{0T}^2=\frac{4\,\Cb_{44}}{\Co_{44}}\,x_T^2\,\frac{Q_T}{1+Q_T}.
\label{eq:full}
\end{equation}
The full relation is the reduced one with $Q\to Q/(1+gQ)$, $g=\tfrac32$ for longitudinal and $g=1$ for transverse waves. The denominator is a geometric resummation of the stress-sector self-energy. Equation~\eqref{eq:full} is evaluated from $c_{11}$, $c_{12}$, $c_{44}$, $\rho$ and
$\ell$ as follows. The root eigenvalues $b$ and $c$ of Eq.~\eqref{eq:eigs} give
$m=(2b+3c)/10$ and $\nuL=b-c$. These give the bare moduli of Eq.~\eqref{eq:bare} and the
bare reference wave numbers $\bar x_{0L}$ and $\bar x_{0T}$. The Voigt moduli give
$x_{0L}$ and $x_{0T}$. The channel functions of Section~\ref{sec:closed} then give $Q_L$
and $Q_T$ by Eq.~\eqref{eq:Q} and each relation in Eq.~\eqref{eq:full} is solved for the
complex root $x$ that tends to the Voigt wave number at low frequency. The phase velocity
is $\omega/\Real k$ and the attenuation is $\Imag k$.

Instead of a single exponential, a sum of exponentials is often used to represent the two-point correlation function when evaluating scattering theories with digitized microstructures \cite{HRLclosed,Sha2020}. In this case each channel function becomes the corresponding weighted sum with $x$ and $x_0$ rescaled by each length. Equations~\eqref{eq:dL}--\eqref{eq:full} hold unchanged.

As a check, Eqs.~\eqref{eq:red} and \eqref{eq:full} were compared with a direct numerical construction of the $9\times9$ self-energy by three-dimensional quadrature at complex frequency. The agreement is at the level of rounding error.

\section{Asymptotes}
\label{sec:asym}

The relations of Section~\ref{sec:closed} must still be solved numerically for their
roots. In three regimes they simplify enough to give explicit results. In the Rayleigh
regime the wavelength is long compared with the grains. In the stochastic regime it is
short compared with the grains, but the accumulated shift of the wave number is still
small and in the geometric regime that shift is large. For the displacement formulation
these asymptotes were derived by Huang, Rokhlin and Lowe \cite{HRLclosed}.
Sections~\ref{sec:rayleigh}--\ref{sec:geom} restate them in the present notation and
extend them to the energy formulation and Section~\ref{sec:branches} gives approximate
closed forms that follow all three roots between the regimes. Throughout this section a
star marks the constants that sit inside the self-energy. For the displacement
formulation $\nu_*=\nu$ and $C^*=\Co$ and for the energy formulation $\nu_*=\nub$ and
$C^*=\Cb$, with $x^*_0=\omega\ell\sqrt{\rho/C^*}$ in both. Unstarred $x_{0L}$, $x_{0T}$,
$\Co_{11}$ and $\Co_{44}$ are Voigt values.

\subsection{Rayleigh limit}
\label{sec:rayleigh}

At low frequency the channel functions tend to
\begin{equation}
\cA\to\tfrac{56}{5}\left(1+2\ii\,x_0^{*3}\right),\qquad
\cB\to\tfrac{84}{5}\left(1+2\ii\,x_0^{*3}\right),\qquad
\cC\to\tfrac{126}{5}\left(1+2\ii\,x_0^{*3}\right),
\end{equation}
where $x^*_0$ is the reference wave number. Then $Q_T=\tfrac32Q_L$ in Eqs.~\eqref{eq:red} and~\eqref{eq:full} and all relations reduce to a complex correction $\Delta\mu$ to the
shear modulus within the effective wave numbers, 
\begin{equation}
k_T=\omega\sqrt{\frac{\rho}{\Co_{44}-\Delta\mu}},\qquad
k_L=\omega\sqrt{\frac{\rho}{\Co_{11}-\tfrac43\Delta\mu}} .
\label{eq:kRay}
\end{equation}
The real part of $\Delta\mu$ gives the quasi-static velocity and its imaginary part gives
the Rayleigh attenuation. The three relations differ only in how $\Delta\mu$ depends on a
common correction $\Delta\mu_0$,
\begin{equation}
\Delta\mu=
\begin{cases}
\Delta\mu_0 & \text{displacement and reduced energy relations},\\[4pt]
\dfrac{\Delta\mu_0}{1+\Delta\mu_0/4\Cb_{44}} & \text{full energy relation},
\end{cases}
\label{eq:dmufull}
\end{equation}
where
\begin{equation}
\Delta\mu_0=\frac{\nu_*^2}{125}\left[\frac{2}{C^*_{11}}\left(1+2\ii\,x_{0L}^{*3}\right)
+\frac{3}{C^*_{44}}\left(1+2\ii\,x_{0T}^{*3}\right)\right].
\label{eq:dmu}
\end{equation}
For a general correlation function $x_0^3$ is replaced by $k_0^3V_{\mathrm{eff}}/8\pi$,
with $V_{\mathrm{eff}}$ the volume integral of the correlation function. In the Born
approximation the displacement version of Eq.~\eqref{eq:kRay} is Weaver's Rayleigh
result \cite{Weaver}. Explicit forms for the Rayleigh attenuations can be obtained from Eq.~\eqref{eq:kRay} when $|\Delta\mu|\ll\Co$,
\begin{equation}
\alpha_T\ell=\frac{x_{0T}\,\Imag\Delta\mu}{2\,\Co_{44}},\qquad
\alpha_L\ell=\frac{2\,x_{0L}\,\Imag\Delta\mu}{3\,\Co_{11}}
\label{eq:alphaRay}
\end{equation}
where $\Imag\Delta\mu=\Imag\Delta\mu_0$ for the displacement and reduced relations and
$\Imag\Delta\mu\approx\Imag\Delta\mu_0/(1+\Real\Delta\mu_0/4\Cb_{44})^2$ for the full
relation.
The attenuation therefore grows as the fourth power of frequency. For strong
anisotropy $\Delta\mu$ is not small compared with $\Co_{44}$ and Eq.~\eqref{eq:kRay}
should be used directly, as in Table~\ref{tab:Li}.

Table~\ref{tab:Li} evaluates these formulas for lithium, which is a case where the low-frequency behavior seen in finite-element simulations deviates significantly from the predictions of the displacement theory \cite{Huang2022}. The second term of
Eq.~\eqref{eq:dmu} dominates as the static correction scales as $\nu_*^2/C^*_{44}$ while its imaginary part scales as $\nu_*^2/C^{*\,5/2}_{44}$ with the extra factor of $C^{*\,-3/2}_{44}$
coming from $x_{0T}^{*3}$. Relative to the displacement formulation, the energy
formulation increases $\nu_*^2$ by the factor $\nub^{\,2}/\nu^2=1.21$ and decreases
$C^*_{44}$ by the factor $\Co_{44}/\Cb_{44}=1.20$. It therefore raises the static
correction by about $1.21\times1.20=1.45$ and the imaginary part by about
$1.21\times1.20^{5/2}=1.21\times1.58=1.91$. The full relation then divides the static
correction by $1+\Real\Delta\mu_0/4\Cb_{44}=1.095$ and, to leading order, the imaginary
part by the square of that factor. These estimates assume a small correction. Table~\ref{tab:Li} uses Eq.~\eqref{eq:kRay} directly, which raises the attenuation ratios of the reduced relation to 2.02 and 2.30 because the effective modulus in the denominator is also lower.

\begin{table}[t]
\centering
\caption{Rayleigh limit for lithium from Eqs.~\eqref{eq:kRay}--\eqref{eq:dmu}. Moduli in GPa. Attenuations are relative to the displacement relation. The self-consistent shear modulus is 4.32 GPa.}
\label{tab:Li}
\small
\begin{tabular}{lrrr}
\toprule
 & Displacement & Energy, reduced & Energy, full\\
\midrule
$\nu_*^2$ (GPa$^2$) & 292.4 & 354.2 & 354.2\\
$C^*_{11}$, $C^*_{44}$ & 20.24, 6.18 & 18.86, 5.15 & 18.86, 5.15\\
$\Real\Delta\mu$ & 1.37 & 1.95 & 1.78\\
Effective shear modulus & 4.81 & 4.23 & 4.40\\
$V_L/V_{0L}-1$ & $-4.61\%$ & $-6.65\%$ & $-6.06\%$\\
$V_T/V_{0T}-1$ & $-11.75\%$ & $-17.28\%$ & $-15.65\%$\\
Rayleigh attenuation, $L$ & 1 & 2.02 & 1.66\\
Rayleigh attenuation, $T$ & 1 & 2.30 & 1.81\\
\bottomrule
\end{tabular}
\end{table}

\subsection{Stochastic asymptote}

The stochastic regime is $1\ll x_0\ll 1/(2\sqrt{e})$. Here $e=e_L=\nu_*^2/(525\,\Co_{11}C^*_{11})$ for
longitudinal and $e=e_T=\nu_*^2/(1050\,\Co_{44}C^*_{44})$ for transverse waves. For the displacement formulation
these are the coefficients of Eq.~\eqref{eq:geo}. In this regime the shift of the effective wave number is small compared with the distance $1/\ell$
of the own-channel pole of $P$ from the real axis. This pole, at $x=x^*_0+\ii$, comes from
near-forward scattering because for $x_0\gg1$ the spectral density $\tilde W(\mathbf p-\mathbf s)$
restricts the intermediate wave vector $\mathbf s$ to a neighborhood of $\mathbf p$. Thus, it dominates the channel functions and leads to
\begin{align}
x_L&\approx x_{0L}\left\{1+\frac{\nu_*^2}{1050\,\Co_{11}}\left[\frac{20+8\ii\,x^*_{0L}}{C^*_{11}}-\frac{20}{\Co_{11}-C^*_{44}}\right]\right\},\\
x_T&\approx x_{0T}\left\{1+\frac{\nu_*^2}{2100\,\Co_{44}}\left[\frac{20}{C^*_{11}-\Co_{44}}+\frac{35+14\ii\,x^*_{0T}}{C^*_{44}}\right]\right\},
\end{align}
where the attenuations follow from extracting the imaginary parts, 
\begin{equation}
\alpha_L\ell=\frac{4}{525}\,\frac{\nu_*^2\,x_{0L}\,x^*_{0L}}{\Co_{11}C^*_{11}},\qquad \alpha_T\ell=\frac{1}{150}\,\frac{\nu_*^2\,x_{0T}\,x^*_{0T}}{\Co_{44}C^*_{44}} .
\end{equation}
The displacement transverse result is Eq.~(106) of Stanke and Kino~\cite{StankeKino}. In this regime $Q$ is small, so the reduced and full relations share the asymptote. In the energy formulation the bare pole is detuned from the Voigt wave number. Relative to the pole width the detuning is $\delta_L=2\nuL^2\bar x_{0L}/25\Co_{11}$ and $\delta_T=3\nuL^2\bar x_{0T}/50\Co_{44}$ and the pole term is multiplied by $(1-\ii\delta)^{-1}$, which is neglected here. For iron $\delta_L=0.010\,\bar x_{0L}$ and $\delta_T=0.024\,\bar x_{0T}$ and for lithium $0.034\,\bar x_{0L}$ and $0.083\,\bar x_{0T}$. The stochastic regime is narrow. For aluminum at $x_{0L}=10$ the longitudinal asymptote gives the velocity shift to 2\% and the attenuation to 13\%. For iron it is nearly absent.

\subsection{Geometric asymptote}
\label{sec:geom}

As $x_0\to\infty$ at a fixed ratio of effective to reference wave number, $F_1$ and $F_2$
tend to $1$ and each channel function reduces to its pole coefficient times
$x^2/(x^2-x_0^2)$, where $x_0$ is the reference wave number of the intermediate wave,
\begin{equation}
\cA\to\frac{16\,x^2}{x^2-x_0^2},\qquad \cB\to\frac{20\,x^2}{x^2-x_0^2},\qquad
\cC\to\frac{28\,x^2}{x^2-x_0^2}.
\label{eq:chanG}
\end{equation}
The dispersion relations then depend on the effective wave number only through
$w=(k/k_0)^2$ and become algebraic. Here $k_0$ is the Voigt wave number of the incident wave.
For the displacement formulation, with $K=c_L/c_T$,
\begin{equation}
\begin{aligned}
w-1&=e_L\,w^2\left[\frac{16}{w-1}+\frac{20K^2}{w-K^2}\right], & e_L&=\frac{\nu^2}{525\,(\Co_{11})^{2}},\\
w-1&=e_T\,w^2\left[\frac{28}{w-1}+\frac{20}{K^2w-1}\right], & e_T&=\frac{\nu^2}{1050\,(\Co_{44})^{2}} .
\end{aligned}
\label{eq:geo}
\end{equation}
For the energy formulation, Eq.~\eqref{eq:chanG} turns the scattering functions of
Eq.~\eqref{eq:Q} into
\begin{align}
Q^G_L&=\frac{\nuL^2}{525}\left[\frac{16\,w}{\Cb_{11}(w-\Co_{11}/\Cb_{11})}+\frac{20\,w}{\Cb_{44}(w-\Co_{11}/\Cb_{44})}\right],\\
Q^G_T&=\frac{\nuL^2}{525}\left[\frac{20\,w}{\Cb_{11}(w-\Co_{44}/\Cb_{11})}+\frac{28\,w}{\Cb_{44}(w-\Co_{44}/\Cb_{44})}\right],
\end{align}
which enter $w-1=(8\Cb_{44}/\Co_{11})\,w\,Q$ for $L$ and $w-1=(4\Cb_{44}/\Co_{44})\,w\,Q$
for $T$, with $Q\to Q/(1+gQ)$ for the full relation. The poles now sit at ratios of
Voigt to bare moduli and not at the corresponding ratios of Voigt moduli because
the intermediate waves travel at the bare speeds. Each equation has three real roots,
which are the limiting phase velocities $V/V_0=w^{-1/2}$ of the three branches found by
Huang, Rokhlin and Lowe \cite{HRLprl,HRLmult}. For the displacement formulation
Eq.~\eqref{eq:geo} is the cubic of Ref.~\cite{HRLclosed}. Table~\ref{tab:geo} lists the
roots of all three relations. They agree to within $0.001$ with the roots of
Eqs.~\eqref{eq:dL}--\eqref{eq:full} at $x_0=400$, which also give the attenuations listed
in the table. Figures~\ref{fig:Cu} and~\ref{fig:LiFD} show the approach to these limits for copper and lithium with a multi-term correlation function.

The attenuations are not contained in the algebraic equations, whose roots are real. They
are set by the distance $1/\ell$ of the poles from the real axis. For the displacement
formulation and weak anisotropy, keeping this distance for the own-channel pole gives the
two roots near the incident wave as
\begin{equation}
x_L\approx x_{0L}\left(1\pm2\sqrt{e_L}\right)+\frac{\ii}{2},\qquad
x_T\approx x_{0T}\left(1\pm\sqrt{7e_T}\right)+\frac{\ii}{2},
\label{eq:geoweak}
\end{equation}
so that both have $2\alpha\ell\to1$. For the longitudinal entries of Table~\ref{tab:geo} the minus sign is the effective wave [Eq.~(107) of Stanke and Kino~\cite{StankeKino}] and
the plus sign is the second propagating mode, which is root 2. For the transverse entries the assignment is reversed. At finite anisotropy the two roots share
the attenuation unequally, with values of $2\alpha\ell$ that sum to about $2$
(Table~\ref{tab:geo}). For transverse waves the split is large even for iron because the
cross-channel pole lies close to the incident wave. The third root, near the
cross-channel pole, has $2\alpha\ell$ between $1.7$ and $2$.

In the energy formulation the own-channel pole lies at $\bar x_0+\ii$, detuned from the
incident wave number by an amount that grows in proportion to $x_0$. For longitudinal
waves the same pole approximation gives
\begin{equation}
x_L\approx x_{0L}+\frac{d\pm R}{2}+\frac{\ii}{2}\left(1\pm\frac{d}{R}\right),\qquad
R=\sqrt{d^2+16\,e_L\,x_{0L}\bar x_{0L}},
\label{eq:geoenergy}
\end{equation}
where $e_L=\nub^{\,2}/(525\,\Co_{11}\Cb_{11})$ and
$d=\bar x_{0L}-x_{0L}-8g\nuL^2\bar x_{0L}/(525\,\Cb_{11})$, the last term being the shift of
the pole in the full relation. Because $d/R$ is independent of frequency, the effective
wave is less attenuated than root 2 at all high frequencies, with
$2\alpha\ell\approx1-d/R$ and $1+d/R$. For iron and lithium Eq.~\eqref{eq:geoenergy} is
within 6\% of the exact attenuation of the effective wave and within 10\% of that of the
root 2, which it underestimates because the cross channel also contributes. For
transverse waves the cross-channel pole invalidates the approximation and the values of
Table~\ref{tab:geo} should be used. For the displacement formulation, closed forms for
the limiting attenuations are given in Ref.~\cite{HRLclosed}.

For a sum of exponentials the algebraic equations and their roots are unchanged. The limiting attenuations of Table~\ref{tab:geo} then hold with $\ell$ replaced by $-1/W'(0)$, which is the mean line intercept of the microstructure, because the weighted distances of the poles from the real axis sum to $-W'(0)$. The roots for the two series of Section~\ref{sec:fedata}, followed to $2k_{0L}a=4\times10^4$, agree with this within 0.1\%.

\begin{table}[t]
\centering
\caption{Roots of the geometric-limit equations and their attenuations $2\alpha\ell$,
from the roots of Eqs.~\eqref{eq:dL}--\eqref{eq:full} at $x_0=400$ with a
single-exponential correlation function. Roots are numbered as in Section~\ref{sec:branches} and were identified by continuation in frequency. The single-crystal constants of copper are given in the caption of Table~\ref{tab:static}.}
\label{tab:geo}
\small\setlength{\tabcolsep}{5pt}
\begin{tabular}{lcrrrrrr}
\toprule
 & & \multicolumn{2}{c}{Displacement} & \multicolumn{2}{c}{Energy, reduced} & \multicolumn{2}{c}{Energy, full}\\
\cmidrule(lr){3-4}\cmidrule(lr){5-6}\cmidrule(lr){7-8}
 & Root & $k/k_0$ & $2\alpha\ell$ & $k/k_0$ & $2\alpha\ell$ & $k/k_0$ & $2\alpha\ell$\\
\midrule
Fe, $L$ & 1 & 0.957 & 0.99 & 0.958 & 0.89 & 0.957 & 0.92\\
        & 2 & 1.042 & 1.06 & 1.050 & 1.16 & 1.049 & 1.14\\
        & 3 & 1.869 & 1.92 & 1.921 & 1.91 & 1.897 & 1.93\\[3pt]
Fe, $T$ & 3 & 0.546 & 1.99 & 0.551 & 1.99 & 0.549 & 1.99\\
        & 2 & 0.891 & 1.16 & 0.896 & 1.09 & 0.893 & 1.14\\
        & 1 & 1.179 & 0.81 & 1.212 & 0.87 & 1.201 & 0.85\\[3pt]
Cu, $L$ & 1 & 0.958 & 0.99 & 0.960 & 0.88 & 0.958 & 0.92\\
        & 2 & 1.041 & 1.05 & 1.050 & 1.17 & 1.049 & 1.14\\
        & 3 & 2.022 & 1.92 & 2.096 & 1.91 & 2.062 & 1.94\\[3pt]
Cu, $T$ & 3 & 0.505 & 1.99 & 0.510 & 1.99 & 0.509 & 1.99\\
        & 2 & 0.879 & 1.17 & 0.885 & 1.09 & 0.881 & 1.15\\
        & 1 & 1.209 & 0.79 & 1.256 & 0.86 & 1.240 & 0.83\\[3pt]
Li, $L$ & 1 & 0.927 & 1.00 & 0.931 & 0.83 & 0.926 & 0.91\\
        & 2 & 1.069 & 1.14 & 1.104 & 1.33 & 1.099 & 1.27\\
        & 3 & 1.936 & 1.76 & 2.179 & 1.70 & 2.062 & 1.81\\[3pt]
Li, $T$ & 3 & 0.547 & 1.96 & 0.564 & 1.95 & 0.559 & 1.97\\
        & 2 & 0.841 & 1.27 & 0.857 & 1.17 & 0.850 & 1.27\\
        & 1 & 1.386 & 0.66 & 1.615 & 0.72 & 1.521 & 0.72\\
\bottomrule
\end{tabular}
\end{table}

\subsection{Approximate closed forms for the three branches}
\label{sec:branches}

Each root of a dispersion relation of Section~\ref{sec:closed} is a mode of the
coherent, ensemble-averaged field and in this sense all of them are effective waves.
Following convention, we reserve the term \emph{effective wave} for root 1, the root that
reduces at low frequency to the quasi-static wave of the Rayleigh limit and carries
almost all of the coherent field there. It is the wave whose velocity and attenuation have
been the focus of most work on polycrystals since Stanke and Kino~\cite{StankeKino}. Each
relation has two further roots \cite{HRLprl,HRLclosed}, which originate at the poles of
the channel functions of Section~\ref{sec:closed}. In the Bourret self-energy the incident
wave scatters into an intermediate wave of either type. The \emph{own channel} is the one
in which the intermediate wave has the same type as the incident wave, $L\to L$ for
longitudinal and $T\to T$ for transverse waves. The \emph{cross channel} is the one in
which it has the other type. Each channel has a pole at the reference wave number of its
intermediate wave, displaced by $\ii$. Root 2 starts at the own-channel pole and root 3 at
the cross-channel pole. At low frequency both decay within about one correlation length
and carry little weight, which is why they have usually been ignored. At high frequency
root 2 approaches the incident wave number and roots 1 and 2 together form the two modes
seen in the simulations of Ref.~\cite{HRLprl}. Reference~\cite{HRLmult} obtains the share of each root in the coherent field from its residue and finds that two roots share the field at short wavelengths while the third carries little. For the displacement formulation, Ref.~\cite{HRLclosed} gives
roots 1 and 2 in the stochastic regime from the own-channel pole alone, which places both
at the Voigt wave number below the exceptional point. It gives no expression for root 3
outside the geometric regime. The approximations below follow all three roots from the
stochastic to the geometric regime and apply to all three dispersion relations. Each keeps
one pole exactly and replaces the remaining terms by their high-frequency constants from
Eq.~\eqref{eq:chanG}.

For an incident wave of type $P$, the subscripts $o$ and $c$ denote the own and cross
channels. The starred moduli $C^*_o$ and $C^*_c$ give the reference wave numbers
$x^*_o=\omega\ell\sqrt{\rho/C^*_o}$ and $x^*_c=\omega\ell\sqrt{\rho/C^*_c}$ and the poles
$\kappa_o=x^*_o+\ii$ and $\kappa_c=x^*_c+\ii$. The channel weights are $c_o=16$ for
$P=L$, $c_o=28$ for $P=T$, and $c_c=20$ for both. Every relation of
Section~\ref{sec:closed} has the form
\begin{equation}
x^2-x_0^2=\beta\,x^2\,\frac{Q}{1+gQ},
\label{eq:generic}
\end{equation}
where $x_0$ is the Voigt wave number of the incident wave. For the displacement
formulation $Q$ carries the amplitude $q_0=\nu^2/525$, $g=0$, and $\beta=1/\Co_{11}$ for $L$
and $1/2\Co_{44}$ for $T$. For the energy formulation $q_0=\nuL^2/525$ and
$\beta=8\Cb_{44}/\Co_{11}$ for $L$ and $4\Cb_{44}/\Co_{44}$ for $T$. The reduced relation
has $g=0$ and the full relation has $g=\tfrac32$ for $L$ and $g=1$ for $T$.

\paragraph{Roots 1 and 2} Keeping the own-channel pole exactly and replacing every other
term by its high-frequency constant at $x=x_0$ gives
\begin{equation}
Q\approx\frac{q_p}{y-\kappa_o^2}+q_c,\qquad q_p=\frac{q_0\,c_o\,x_o^{*2}}{C^*_o},\qquad
q_c=q_0\left[\frac{c_o}{C^*_o}+\frac{c_c}{C^*_c}\,\frac{x_0^2}{x_0^2-x_c^{*2}}\right],
\end{equation}
with $y=x^2$. The dispersion relation then becomes the quadratic
\begin{equation}
\left(y-x_0^2\right)\left[(1+gq_c)\left(y-\kappa_o^2\right)+gq_p\right]
=\beta\,y\left[q_p+q_c\left(y-\kappa_o^2\right)\right],
\label{eq:quad12}
\end{equation}
whose two solutions are roots 1 and 2. With $q_c=0$, $g=0$ and
$y-x_0^2\approx2x_0(x-x_0)$ it reduces to the two-root formula of Ref.~\cite{HRLclosed}.
The constant $q_c$ supplies the velocity offsets of the two roots. At high frequency
Eq.~\eqref{eq:quad12} tends to the geometric-limit equations of the previous subsection,
with the cross-channel term evaluated at the incident wave number.

\paragraph{Root 3} Near the cross-channel pole, with the own-channel terms replaced by
their high-frequency constant at that pole, the third root is
\begin{equation}
y_3\approx y_p+\frac{\beta\,y_p\,q_p'}{(1+gq_r)^2\,(y_p-x_0^2)},\qquad
y_p=\kappa_c^2-\frac{g\,q_p'}{1+gq_r},
\label{eq:root3}
\end{equation}
where
\begin{equation}
q_p'=\frac{q_0\,c_c\,x_c^{*2}}{C^*_c},\qquad
q_r=q_0\left[\frac{c_c}{C^*_c}+\frac{c_o}{C^*_o}\,\frac{\kappa_c^2}{\kappa_c^2-\kappa_o^2}\right].
\end{equation}
Here $y_p$ is the position of the cross-channel pole of $Q/(1+gQ)$. For $g=0$,
Eq.~\eqref{eq:root3} reduces to $y_3\approx\kappa_c^2\left[1+\beta q_p'/(\kappa_c^2-x_0^2)\right]$.

\paragraph{Where the branches start} In the displacement formulation the poles lie at the
Voigt wave numbers. At low frequency roots 2 and 3 therefore sit at $x_0+\ii$ of their
channels and the two-root formula of Ref.~\cite{HRLclosed} places both near-incident
roots at the Voigt speed below the exceptional point. In the energy formulation the poles
lie at the bare wave numbers, which exceed the Voigt ones by the factor
$\sqrt{\Co/\Cb}$. This factor is 1.010 for $L$ and 1.025 for $T$ in iron, 1.036 and 1.096
in lithium, and 1.102 and 1.132 in SrMgSn. In the full relation the poles of
$Q/(1+gQ)$ are shifted further, to $y_p$ of Eq.~\eqref{eq:root3} for the cross channel and
to $\kappa_o^2-gq_p/(1+gq_c)$ for the own channel. Because the own-channel pole is detuned
from the incident wave number, the two near-incident roots are further apart near the
exceptional point than in the displacement formulation. Since all poles lie at larger wave
numbers, the second and third branches also travel more slowly than in the displacement
formulation, which is the direction required by the simulations. For SrMgSn the slow mode
travels at about 1.17~km/s in the simulations, at 1.6--1.7~km/s in the displacement
formulation and at 1.2--1.5~km/s in the energy formulation (Table~\ref{tab:Sr}).

\paragraph{Number of roots and accuracy} For a single-exponential correlation function an argument-principle count gives exactly three roots with $\Imag x>0$ and none with $\Imag x<0$ for each of the three relations, for the materials and frequencies tested. Against the exact roots at $5\le x_0\le100$, Eqs.~\eqref{eq:quad12} and \eqref{eq:root3} give the real parts to 0.4\% for iron and 2\% for lithium and the attenuations to 4\% and 11\%. The exception is the attenuation of the longitudinal effective wave for $x_0\lesssim10$, which Eq.~\eqref{eq:quad12} underestimates because it omits the conversion into transverse waves. Section~S2 of the supplementary material gives the details and shows the three roots for iron and lithium for both polarizations (Figs.~S1 to~S4).

\section{Comparison with numerical simulations}
\label{sec:fe}

This section tests the Bourret relations of Sections~\ref{sec:closed}
and~\ref{sec:asym} against numerical simulations of wave propagation in
polycrystals. Section~\ref{sec:fedata} describes the data and the correlation functions.
Section~\ref{sec:twelve} compares the velocity and attenuation of the longitudinal
effective wave with published FE results for twelve cubic materials with Zener ratios from 0.25 to 9. Section~\ref{sec:lifd} checks the lithium case independently, with simulations made by a different numerical scheme and a correlation function measured on the simulated microstructure.
Section~\ref{sec:srmgsn} compares the two longitudinal modes observed in the strongly
anisotropic SrMgSn. The comparison stays at the Bourret level. Corrections beyond it are
the subject of Section~\ref{sec:sc}.

\subsection{Data and inputs}
\label{sec:fedata}

We use the longitudinal attenuation and phase velocity of Huang \emph{et al.} \cite{Huang2022} for twelve cubic materials with a Poisson--Voronoi microstructure (from their supplementary data) and the two longitudinal modes of SrMgSn reported by Huang, Rokhlin and Lowe \cite{HRLprl}. For the two-point correlation function we use the eight-term exponential series that Sha \emph{et al.} \cite{Sha2020} fitted to the correlation function measured on FE microstructures of this type (their Table~IV), which is the correlation function behind the correlation length $a_C\approx0.23$ mm used in Refs.~\cite{HRLprl,HRLclosed}. The printed coefficients are large, alternate in sign and are rounded to six figures, so that as printed they give $W(0)=0.996$. We adjusted them within their rounding intervals to restore $W(0)=1$ and the mean line intercept (0.346 mm), correlation length (0.2309 mm) and effective grain volume (0.1449 mm$^3$) stated in Ref.~\cite{Sha2020} and evaluated the weighted sums in extended precision. Three lengths appear below. Each exponential term of the series carries its own length in place of $\ell$. For the twelve materials, frequency and attenuation are scaled by the mean line intercept $a$, as in Ref.~\cite{Huang2022}. For SrMgSn the attenuation is scaled by the correlation length $a_C$, as in Ref.~\cite{HRLprl}. In the Rayleigh formulas of Section~\ref{sec:rayleigh} the effective grain volume replaces $8\pi\ell^3$. With this correlation function the displacement relation reproduces the deviation reported for lithium in Ref.~\cite{Huang2022} (63.9\% in attenuation, against 63.7\%). All curves are numerical roots of the full dispersion relations. No Born approximation is made. Each curve follows the effective wave, root 1 of Section~\ref{sec:branches}, by continuation in frequency. The FE data are for longitudinal waves and the comparison is restricted accordingly.

To confirm the low-frequency behavior of the FE data independently, we repeated the lithium case with a different numerical scheme, a fourth-order method that will be described elsewhere \cite{LeoKube}. The FE calculations advance the solution in time with the central difference (leapfrog) scheme at a time step limited by the Courant--Friedrichs--Lewy condition \cite{Huang2022}. The scheme used here is not of the leapfrog type and its time step is not subject to that condition. It was chosen for this reason, so that the two sets of simulations do not share the numerical error of the time integration. These simulations serve here as a check on the FE data and are not themselves a subject of this paper. They use the single-crystal constants of Table~\ref{tab:const} and three Poisson--Voronoi models built to the specifications of Ref.~\cite{Huang2022}, which together cover $2k_{0L}a$ from 0.18 to 22. The coherent field is the average over 20 realizations. The velocity and attenuation are those of its dominant mode and the phase velocity is corrected for numerical dispersion. The models, this correction and the checks of the numerical error are described in Section~S1 of the supplementary material. In the Rayleigh region the numerical error of the velocity is expected to be a few hundredths of a percentage point, an order of magnitude below the differences of 0.2 to 0.5 points examined in Section~\ref{sec:lifd}. Results from different pulses and models overlap, so they are reduced to medians over 36 logarithmically spaced intervals of $2k_{0L}a$. The mean line intercept of these models is $a=0.3445$ mm. Their correlation function was measured on the largest tessellation, which gives a correlation length of 0.2331 mm and an effective grain volume of 0.1537 mm$^3$. We represent it by a 16-term exponential series that reproduces both and evaluate the roots in extended precision.

\subsection{Twelve materials}
\label{sec:twelve}

Table~\ref{tab:rms} gives the root-mean-square deviation from the FE points in the Rayleigh region, taken as the range of $2k_{0L}a$ given in the caption. Against the FE data the full relation gives the most accurate velocity for every material except aluminum, where all three are at the noise level. For lithium the error falls from 1.85\% to 0.18\%, comparable to the 0.16\% of the fitted semi-analytical model of Ref.~\cite{Huang2022}. Section~\ref{sec:lifd} shows the lithium case and checks it with independent simulations. The improvement holds for $A<1$ as well as $A>1$. Attenuation for $A>1$ improves by a third to a half but remains low. The reduced relation gives the smaller attenuation error for $A>1$, although it drops terms that the full relation keeps. Its static shear modulus lies below the self-consistent value, whereas that of the full relation lies above it (Table~\ref{tab:static}). The larger attenuation of the reduced relation therefore comes with an over-correction of the modulus. For lithium the expansion parameter of the energy formulation is $-0.91$ (Table~\ref{tab:const}), which is not small, so the agreement there is not guaranteed by the order of the truncation. The remaining deficit in attenuation for $A>1$ lies beyond the Bourret approximation and is the subject of Section~\ref{sec:sc}.

\begin{figure}[t]
\centering
\includegraphics{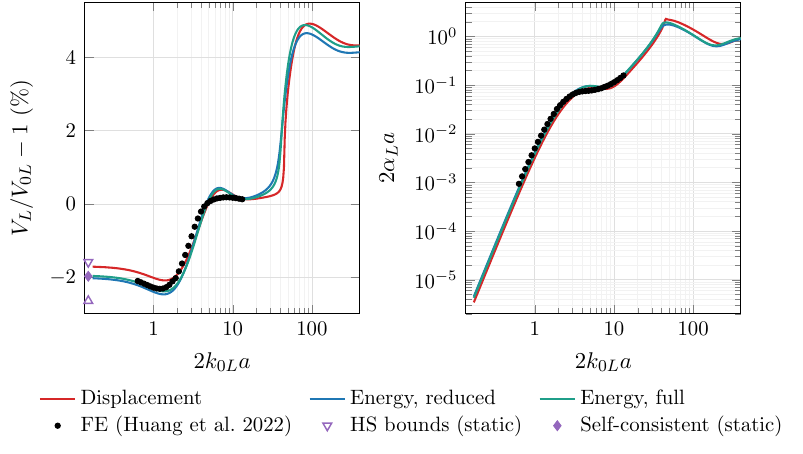}
\caption{Copper, longitudinal waves. FE data of Ref.~\cite{Huang2022} against the displacement relation and the reduced and full relations of the energy formulation, all in the Bourret approximation. The triangles and the diamond at the left edge of the velocity panel mark the zero-frequency limits that follow from the Hashin--Shtrikman bounds and from the self-consistent modulus (Section~\ref{sec:sc}). The curves are continued beyond the simulated range into the geometric regime of Section~\ref{sec:geom}.}
\label{fig:Cu}
\end{figure}

Copper ($A=3.14$) is a strongly scattering metal in common engineering use, which makes it a test of the relations for materials of practical interest. Figure~\ref{fig:Cu} shows it from the Rayleigh region into the geometric regime. From the lowest FE frequency up to $2k_{0L}a\approx1.2$ the full relation is within 0.05 percentage points of the FE velocity. The reduced relation lies 0.11 to 0.14 points below the FE points and the displacement relation 0.24 to 0.27 points above them. These differences are small on the scale of the figure and are quantified in Table~\ref{tab:rms}. The markers at the left edge of the velocity panel give the zero-frequency limits that follow from the Hashin--Shtrikman bounds and from the self-consistent modulus of Section~\ref{sec:sc}. The displacement relation tends to $-1.70\%$, close to the upper bound of $-1.59\%$. The full and reduced relations tend to $-1.95\%$ and $-2.01\%$, on either side of the self-consistent value of $-1.97\%$. In the Rayleigh region the calculated attenuation is 63\%, 83\% and 77\% of the FE value for the displacement, reduced and full relations. Inconel ($A=2.83$) follows the same pattern (Table~\ref{tab:rms}). Figures~S5 to~S7 of the supplementary material show aluminum, iron and Inconel in the same manner and Fig.~S8 shows the four materials with $A<1$.

Between $2k_{0L}a=2$ and 5 all three relations fall below the FE velocity of copper by up to 0.35 to 0.43 points. Near $2k_{0L}a=6.5$ they exceed it by 0.2 to 0.3 points. The calculated attenuation crosses the FE attenuation between $2k_{0L}a=2.5$ and 4 and exceeds it by up to 25\% near $2k_{0L}a=5$. Beyond the simulated range, which ends at $2k_{0L}a=13$, the curves are continued into the geometric regime of Section~\ref{sec:geom}. The velocity rises steeply between $2k_{0L}a=35$ and 70, overshoots the geometric limits of Table~\ref{tab:geo} by about half a percentage point near $2k_{0L}a=90$ and then settles on them. The limits are $+4.37\%$, $+4.17\%$ and $+4.33\%$ for the displacement, reduced and full relations. The displacement relation rises most abruptly, by more than two points between $2k_{0L}a=43$ and 49. The attenuation passes through a maximum of about twice its limiting value. A single-exponential correlation function gives no such maximum, whereas the eight-term and 16-term series of Section~\ref{sec:fedata} give nearly the same one. Beyond the maximum the attenuation falls below its limit before it settles, by 28 to 29\% with the eight-term series and by about 10\% with the 16-term series. This part of the curves depends on the series at distances below about 0.1 mm and should not be read as a prediction. The limit itself does not depend on frequency, although with the eight-term series it is reached within 2\% only beyond $2k_{0L}a\approx1300$ to 1600. No simulations are available in this range.

\begin{table}[t]
\centering
\caption{Root-mean-square deviation from the simulations (\%) for $2k_{0L}a\le1$ ($\le2$ for copper and Inconel), with $a$ the mean line intercept. Deviations are relative to the simulated value of the phase velocity or attenuation at each point. The twelve materials are compared with the FE data of Ref.~\cite{Huang2022} and use the eight-term series of Section~\ref{sec:fedata}. The last row is for the simulations of this work over $0.4\le2k_{0L}a\le1$ with the measured correlation function (Section~\ref{sec:lifd}).}
\label{tab:rms}
\small\setlength{\tabcolsep}{4.5pt}
\begin{tabular}{lr@{\hskip 1.2em}rrr@{\hskip 1.2em}rrr}
\toprule
 & & \multicolumn{3}{c}{Velocity} & \multicolumn{3}{c}{Attenuation}\\
Material & $A$ & Displ. & Red. & Full & Displ. & Red. & Full\\
\midrule
Aluminum & 1.24 & 0.000 & 0.002 & 0.002 & 8.4 & 5.9 & 6.2\\
$A=1.5$ & 1.52 & 0.014 & 0.007 & 0.005 & 14.3 & 8.6 & 9.6\\
$A=1.8$ & 1.83 & 0.041 & 0.023 & 0.014 & 19.8 & 10.8 & 12.8\\
$A=2.4$ & 2.45 & 0.14 & 0.07 & 0.03 & 29.0 & 14.2 & 18.2\\
Inconel & 2.83 & 0.24 & 0.14 & 0.07 & 32.4 & 15.2 & 20.5\\
Copper & 3.14 & 0.23 & 0.17 & 0.10 & 34.5 & 15.3 & 21.3\\
$A=5.0$ & 5.00 & 0.81 & 0.28 & 0.09 & 50.9 & 23.3 & 32.8\\
Lithium & 9.14 & 1.85 & 0.70 & 0.18 & 63.9 & 27.7 & 42.2\\
RbF & 0.45 & 0.16 & 0.08 & 0.05 & 1.0 & 1.9 & 2.6\\
RbCl & 0.31 & 0.36 & 0.22 & 0.06 & 4.5 & 5.3 & 5.9\\
RbBr & 0.28 & 0.45 & 0.30 & 0.05 & 5.5 & 5.8 & 6.6\\
RbI & 0.25 & 0.50 & 0.35 & 0.04 & 7.6 & 5.8 & 8.1\\
\midrule
Li, this work & 9.14 & 2.28 & 0.24 & 0.54 & 62.2 & 24.4 & 39.3\\
\bottomrule
\end{tabular}
\end{table}

\subsection{Independent check for lithium}
\label{sec:lifd}

\begin{figure}[t]
\centering
\includegraphics{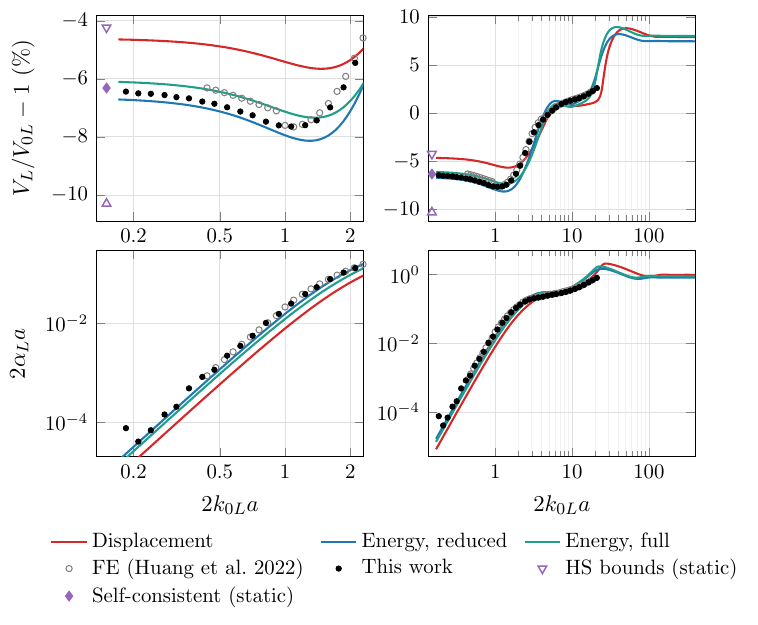}
\caption{Lithium, longitudinal waves. Simulations of this work (filled circles, medians over logarithmic bins) and FE data of Ref.~\cite{Huang2022} (open circles) against the displacement relation and the reduced and full relations of the energy formulation, all in the Bourret approximation with the correlation function measured on the simulated microstructure. The triangles and the diamond at the left edge of the velocity panels mark the zero-frequency limits that follow from the Hashin--Shtrikman bounds and from the self-consistent modulus (Section~\ref{sec:sc}). The left panels show the Rayleigh region and the right panels the full range, where the curves are continued beyond the simulated range into the geometric regime of Section~\ref{sec:geom}.}
\label{fig:LiFD}
\end{figure}

Figure~\ref{fig:LiFD} shows lithium, which has the largest Zener ratio of the twelve materials. It compares the FE data and our simulations with curves calculated from the correlation function measured on the simulated microstructure, so that for our simulations no input is taken from another study. For $2k_{0L}a\le1$ these curves differ from those of the eight-term series, which underlie the lithium row of Table~\ref{tab:rms}, by less than 0.03 percentage points in velocity. Their attenuation is 7\% higher there because the effective grain volume is larger in units of $a^3$. The simulations confirm the behavior of the FE data. For $2k_{0L}a\ge1$ the velocities of the two sets differ by at most 0.3 percentage points and their attenuations agree within 8\% over the whole range. Over $0.4\le2k_{0L}a\le1$, the range covered by the FE points in Table~\ref{tab:rms}, the root-mean-square deviation of the calculated velocity from our simulations is 2.28\% for the displacement relation, 0.24\% for the reduced relation and 0.54\% for the full relation (last row of Table~\ref{tab:rms}). The corresponding values for the FE data are 1.85\%, 0.70\% and 0.18\% with the eight-term series and 1.83\%, 0.72\% and 0.17\% with the curves of Fig.~\ref{fig:LiFD}. With either set both energy relations are within 0.7\% of the simulated velocities, against about 2\% for the displacement relation. At the lowest frequencies our simulated velocities level off between $-6.4\%$ and $-6.5\%$, close to the self-consistent value of $-6.32\%$ marked at the left edge of the figure. Section~\ref{sec:scfe} takes up this comparison. The deviations in attenuation are 62\%, 24\% and 39\%, close to those found with the FE data. The attenuation in the lowest bin, which holds three values, lies above the trend of the others and is outside the range used here.

Below $2k_{0L}a=1$ our velocities are lower than the FE velocities by 0.46 to 0.50 points. The FE velocities step down by 0.50 points between $2k_{0L}a=0.91$ and $1.00$, whereas ours vary smoothly through this interval. Huang et al.~\cite{Huang2022} attribute this step to a change of model. Their mesh is 50~$\mu$m below $2k_{0L}a=1$ and 25~$\mu$m above it. They put the numerical error of their lithium velocities at about 0.4\%. The difference between the two sets of simulations matches this step and is of the size of that error. Our velocities lie between the two energy relations, with the reduced relation 0.22 points below them on average and the full relation 0.50 points above, whereas the FE velocities follow the full relation. The two sets of simulations differ by about 0.5 points, which is comparable to the 0.7 points between the reduced and full relations. The simulations therefore do not decide between these two. They do establish that the energy formulation removes most of the 2\% error of the displacement relation.

Beyond the Rayleigh region all three relations place the rise of the velocity out of its minimum at too high a frequency. For $2k_{0L}a$ between 2 and 4 the calculated velocities fall below our simulated velocities by up to 1.4 percentage points for the displacement relation, 1.6 for the reduced relation and 2.0 for the full relation. From $2k_{0L}a=4$ to 17 the energy relations stay within 0.9 points of them and the displacement relation within 1.1 points. Near the upper end of the simulated range the calculated curves begin a second rise, toward the geometric limits of Table~\ref{tab:geo}, which are $+7.9\%$, $+7.5\%$ and $+8.0\%$ (right panels of Fig.~\ref{fig:LiFD}). Within their range the simulations do not follow it. Our simulated velocities increase from $+2.3\%$ at $2k_{0L}a=19$ to $+2.6\%$ at 21, against $+3.0\%$ to $+4.3\%$ for the reduced relation. The calculated attenuation at $2k_{0L}a=21$ exceeds the simulated value by factors of 1.5, 1.7 and 2.0 for the displacement, reduced and full relations. Beyond the simulated range the curves behave as described for copper in Section~\ref{sec:twelve}. The velocity overshoots its limits by slightly less than one percentage point near $2k_{0L}a=40$ to 50. The attenuation passes through a maximum of about twice its limiting value and falls 8 to 11\% below the limit before it settles.

\subsection{Longitudinal modes of SrMgSn}
\label{sec:srmgsn}

\begin{figure}[t]
\centering
\includegraphics{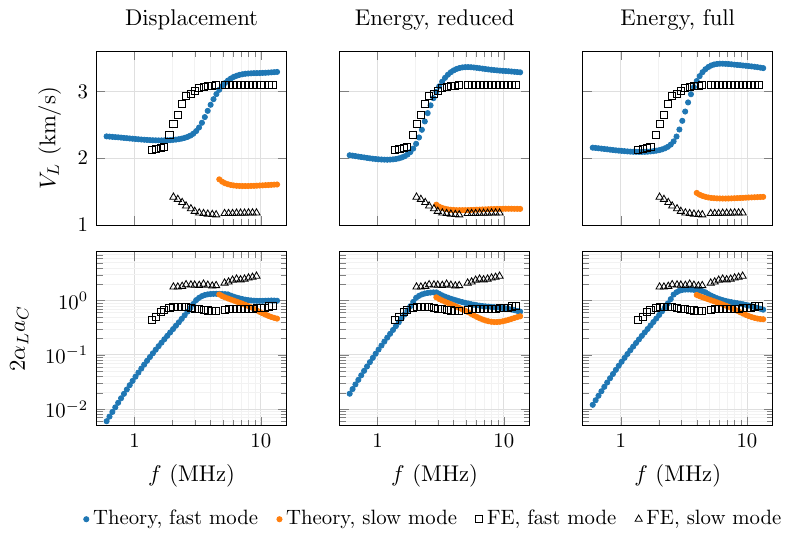}
\caption{SrMgSn longitudinal modes for the displacement relation and the reduced and full relations of the energy formulation. Theory points are peaks of the modulus of the mean Green's function on the real wave-number axis and the attenuation is the half-width at $1/\sqrt2$ of the peak height on its narrower side. Open symbols are FE modes digitized from Fig.~3 of Ref.~\cite{HRLprl}, with squares for the fast mode and triangles for the slow mode. Below the frequency at which the slow mode is resolved the single mode is shown with the fast-mode symbols.}
\label{fig:Sr}
\end{figure}

For SrMgSn ($c_{11}=7$, $c_{12}=4$, $c_{44}=25$ GPa, $A=16.7$) the expansion parameter is $-1.08$, so no truncation is controlled. With a multi-term correlation function each dispersion relation has more than three complex roots because every exponential term contributes its own pole and a further, strongly damped root near it. Huang, Rokhlin and Lowe \cite{HRLclosed} disregard these as products of the fit and follow the three physical roots by continuation from the single-exponential case. With the correlation function used here only two roots carry appreciable weight between 3 and 5 MHz and the weakly attenuated low-frequency root connects continuously to the fast mode. We therefore do not label roots and compare with the simulations using the quantity they measure. Modes are identified from the spectrum, in the same spirit as the Lorentzian fits used for the FE modes \cite{HRLprl}. They are the peaks of the modulus of the mean Green's function on the real wave-number axis. Calvet and Margerin \cite{CalvetMargerin} identified the modes of random media in a similar way from the spectral function, which is the imaginary part of the mean Green's function. The phase velocity is taken from the peak position and the attenuation from the half-width at $1/\sqrt2$ of the peak height, measured on the narrower side of the peak, which is the side not broadened by the neighboring mode. For an isolated root this half-width equals $\Imag k$. A second peak is counted as resolved when the minimum between it and its neighbor lies at least 5\% below it. Figure~\ref{fig:Sr} and Table~\ref{tab:Sr} compare these modes with the FE modes of Ref.~\cite{HRLprl}, which were digitized from the published figure and are approximate. Where two modes are resolved they are called the fast mode and the slow mode, for the theory and the simulations alike.

All three relations show a single mode at low frequency that rises to the fast mode and a slow mode that becomes resolvable at higher frequency. The full relation is closest to the FE points in the low-frequency velocity. The reduced relation follows the rise of the fast mode and the slow-mode velocity most closely. On the fast-mode plateau from 5 to 13~MHz the displacement relation is closest and both energy relations lie about 0.2 to 0.3~km/s above the FE value (Table~\ref{tab:Sr}). In all three the slow mode is resolved at a higher frequency than in the simulations and its attenuation is too low, by a factor of about two to four for the displacement and full relations and up to seven for the reduced relation.

\begin{table}[t]
\centering
\caption{SrMgSn longitudinal modes. FE values digitized from Fig.~3 of Ref.~\cite{HRLprl}. The slow mode is counted as resolved when the minimum of the spectrum between the two peaks lies at least 5\% below the slow-mode peak. Displ.\ and En.\ denote the displacement and energy formulations.}
\label{tab:Sr}
\small\setlength{\tabcolsep}{4.5pt}
\footnotesize
\begin{tabular}{@{}>{\raggedright\arraybackslash}p{0.40\textwidth}rrrr@{}}
\toprule
Feature & FE & Displ. & En., red. & En., full\\
\midrule
Single-mode velocity near 1.5 MHz (km/s) & $\approx2.15$ & 2.27 & 2.00 & 2.10\\
Frequency at which the slow mode is resolved (MHz) & $\approx2.0$ & 4.7 & 2.9 & 3.8\\
Slow-mode velocity, 4--9 MHz (km/s) & $\approx1.17$ & 1.58--1.69 & 1.22--1.24 & 1.40--1.48\\
Fast-mode velocity, 5--13 MHz (km/s) & $\approx3.1$ & 3.09--3.29 & 3.29--3.37 & 3.36--3.42\\
Fast-mode attenuation $2\alpha a_C$, 5--13 MHz & $\approx0.7$--$0.8$ & 0.99--1.33 & 0.64--0.91 & 0.70--1.30\\
Slow-mode attenuation $2\alpha a_C$, 4--9 MHz & $\approx2$--$3$ & 0.69--1.30 & 0.40--0.82 & 0.60--1.28\\
\bottomrule
\end{tabular}
\end{table}

\section{Higher-order local terms and the self-consistent limit}
\label{sec:sc}

Section~\ref{sec:fe} showed that the Bourret relations of the energy formulation reproduce the simulated phase velocities in the Rayleigh region to within 0.7\% but leave the Rayleigh attenuation too low for $A>1$, by up to about 40\% for the full relation (Table~\ref{tab:rms}). The simulated velocities at the lowest frequencies, on the other hand, lie close to the self-consistent estimate of Hershey and Kr\"oner \cite{Hershey,Kroner1958}, within about 0.1 percentage points for our simulations of lithium and 0.3 points for the FE data once dispersion is removed (Section~\ref{sec:scfe}). This section asks which terms of the scattering series beyond the Bourret approximation account for both observations. The starting point is the Rayleigh limit of Section~\ref{sec:asym}, where every relation reduces to a complex correction $\Delta\mu$ to the shear modulus. At zero frequency this correction is a static homogenization result, which can be compared term by term with Kr\"oner's series for the effective modulus \cite{Kroner}. Section~\ref{sec:scref} states the self-consistent modulus that serves as the target. Section~\ref{sec:local} introduces the local closure under which the series can be summed and Section~\ref{sec:diagrams} identifies the corresponding diagrams. Sections~\ref{sec:third} and~\ref{sec:allorders} add the third-order term and then all orders, which recover the self-consistent modulus exactly once the reference medium is itself made self-consistent. Section~\ref{sec:bounds} places the resulting low-frequency limits between the Hashin--Shtrikman bounds, Section~\ref{sec:fourth} classifies the terms that first appear at fourth order, and Section~\ref{sec:scfe} compares the resulting Rayleigh attenuation and quasi-static velocity with the simulations.

\subsection{Static self-consistent reference}
\label{sec:scref}

For cubic crystallites, the self-consistent shear modulus $G$ of Hershey and Kr\"oner is, in the form given by Kube and Turner \cite{KubeTurner}, the lone positive root of
\begin{equation}
\begin{split}
8G^3&{}+(9c_{12}+10c_{44}+5\nu)\,G^2-c_{44}(3c_{12}+14c_{44}+7\nu)\,G\\
&{}-c_{44}(2c_{44}+\nu)(3c_{12}+2c_{44}+\nu)=0.
\end{split}
\label{eq:KT}
\end{equation}
The corresponding self-consistent stiffness tensor is
\begin{equation}
\bC^{\mathrm{SC}} = (c_{11}+2c_{12})\,\bP_1 + 2G\,(\bP_2+\bP_3).
\end{equation}
The rest of this section shows how Eq.~\eqref{eq:KT} emerges from the scattering series and what that implies for the Rayleigh attenuation.

\subsection{Local closure}
\label{sec:local}

Kr\"oner \cite{Kroner} started from the Lippmann--Schwinger equation of the inhomogeneous medium and wrote the effective stiffness as a series in $n$-point correlation functions, $\bC^{\mathrm{eff}}=\avg{\bC}-\avg{\delta\bC\,\bGamma\,\delta\bC}+\avg{\delta\bC\,\bGamma\,\delta\bC\,\bGamma\,\delta\bC}-\dots$ with the mean parts projected out, where $\bGamma$ is the modified Green tensor of a reference medium. He split $\bGamma$ into a part $\bE$ with the radial dependence of a delta function and a part $\bF$ that decays as $r^{-3}$ and depends on direction and classified materials by a grade of disorder. For a material disordered of grade $n$ the terms containing $\bF$ drop out of the correlation functions up to order $n$. Keeping $\bE$ alone, the series sums to $\avg{\bC\,[\bI+\bE\,\delta\bC]^{-1}}\avg{[\bI+\bE\,\delta\bC]^{-1}}^{-1}$. We adopt that closure, in which at every order all fluctuations lie in one grain and are linked by the local part of the reference Green's function. It is also the renormalization used in strong-fluctuation theory \cite{ZhuckLakhtakia}. For statistically isotropic grains $\bE$ is Hill's polarization tensor for a sphere, whose shear part in a medium with bulk modulus $K_b$ and shear modulus $G$ is
\begin{equation}
p(G)=\frac{3(K_b+2G)}{5G(3K_b+4G)}=\frac{1}{15}\left[\frac{2}{K_b+\tfrac43G}+\frac{3}{G}\right].
\label{eq:p}
\end{equation}
The bulk modulus $K_b$ of Eq.~\eqref{eq:eigs} is the same for the crystal and for every reference medium used below. Comparison with Eq.~\eqref{eq:dmu} shows that the static Bourret correction is the second-order term of this series, $\Delta\mu_0=(3\nu_*^2/25)\,p(C^*_{44})$. The grain stiffness has two shear eigenvalues $\lambda$, in the convention of Section~\ref{sec:cubic} where an isotropic medium has $\lambda=2\mu$. They are $c_{11}-c_{12}$ with weight $2/5$ and $2c_{44}$ with weight $3/5$, so every moment is known. About the Voigt medium the eigenvalue fluctuation $d=\lambda-2\Co_{44}$ takes the values $3\nu/5$ and $-2\nu/5$, with moments $m_n=\avg{d^n}=\tfrac25(3\nu/5)^n+\tfrac35(-2\nu/5)^n$. The tensor $p$ multiplies $d$ and because $\mu=\lambda/2$ the series for the shear modulus carries an overall factor $\tfrac12$. The moments $m_n$ are not to be confused with the root-stiffness parameter $m$ of Section~\ref{sec:cubic}. In the Rayleigh limit $p$ acquires the imaginary part of Eq.~\eqref{eq:dmu},
\begin{equation}
\begin{gathered}
\tilde p(G)=\frac{1}{15}\left[\frac{2\,(1+2\ii x_L^3)}{K_b+\tfrac43G}+\frac{3\,(1+2\ii x_T^3)}{G}\right],\\
x_L=\omega\ell\sqrt{\frac{\rho}{K_b+\tfrac43G}},\qquad x_T=\omega\ell\sqrt{\frac{\rho}{G}} .
\end{gathered}
\label{eq:pt}
\end{equation}

\subsection{Diagrammatic form}
\label{sec:diagrams}

Kr\"oner's series is the zero-frequency limit of the series for the self-energy in the Dyson equation and the terms kept in this section can be read off the same diagrams. Figure~\ref{fig:diagrams} uses the conventions of Roy and Kube \cite{RoyKube}. A dot is a scattering vertex, a thin line the propagator of the reference medium, a thick line the mean propagator, and a dashed arc the correlation of the fluctuations at two vertices. In a polycrystal with independently oriented grains the fluctuations at $n$ points are correlated only through grains that contain several of the points. Two vertices joined by an arc lie in one grain and $n\ge3$ vertices joined to a common square lie in one grain and carry the corresponding moment of the fluctuation. The diagrams hold in both formulations with the dictionary of Section~\ref{sec:Bourret}. The vertex is $-\partial_j\gamma_{ijkl}\partial_l$ and the line is $\bG^0$ in the displacement formulation. They are $\bV$ and $\boldsymbol{\mathcal G}^\circ$ in the energy formulation.

The first diagram of Fig.~\ref{fig:diagrams}(b) is the Bourret approximation. The third-order smoothing approximation (TOSA) of Roy and Kube \cite{RoyKube} adds the nested and crossed diagrams, the two strongly connected four-point diagrams, evaluated for centered Gaussian fluctuations. These diagrams are of third order in smoothing and of fourth order in the fluctuation. In the rest of this section orders are counted in the fluctuation. For such fluctuations the odd-order diagrams vanish and the four-point correlation is a sum of products of two-point correlations. They note that real polycrystals typically do not have Gaussian statistics and that the difference could matter for the correction to the Bourret approximation. The single-grain diagrams of orders three and four account for that difference. The stiffness of a grain takes two values of unequal weight, so its third moment does not vanish and its fourth moment is not that of a Gaussian variable.

The self-consistent equation of this section is Fig.~\ref{fig:diagrams}(c). It keeps the single-grain diagrams of every order and replaces each internal line by the local part of the propagator, which is Kr\"oner's tensor $\bE$ at zero frequency and $\tilde p$ in the Rayleigh limit. Using the mean propagator for these lines, in place of the reference propagator, sums the nested diagrams in which the scattering from other grains dresses the lines, which is what makes the reference medium self-consistent. The crossed diagrams and the non-local part of the propagator inside a grain are left out. The sum in Fig.~\ref{fig:diagrams}(c) is the scattering operator of one grain embedded in the effective medium, so it is the same in the displacement and energy formulations. The two formulations differ only when the series is truncated.

\subsection{Third order}
\label{sec:third}

In the displacement formulation the third-order local term is $\tfrac12\avg{d\,p\,d\,p\,d}=\tfrac12p^2m_3$, so that
\begin{equation}
\mu_{\mathrm{eff}}=\Co_{44}-\frac{3\nu^2}{25}\,\tilde p+\frac{3\nu^3}{125}\,\tilde p^{\,2},\qquad \tilde p=\tilde p(\Co_{44}).
\label{eq:d3}
\end{equation}
In the energy formulation the stiffness fluctuation is $4m\bchi+\bchi\!:\!\bchi$, so the third order in $\bchi$ has cross terms between the two pieces and the cube of the first. With $\avg{\chi^3}=6\nuL^3/125$ and $m^2=\Cb_{44}/2$,
\begin{equation}
\mu_{\mathrm{eff}}=\Co_{44}-\Delta\mu_0-\frac{24\,m\,\nuL^3}{125}\,\tilde p\left(1-4\Cb_{44}\tilde p\right),\qquad \tilde p=\tilde p(\Cb_{44}).
\label{eq:e3}
\end{equation}
The two contributions nearly cancel, since the static value of $4\Cb_{44}\,p(\Cb_{44})$ is about $0.95$. Expanded in powers of $\nu$ at fixed $c_{12}$ and $c_{44}$, the Bourret results of both formulations agree with the root of Eq.~\eqref{eq:KT} through $\nu^2$. With the third-order terms of Eqs.~\eqref{eq:d3} and \eqref{eq:e3} both agree through $\nu^3$. Write the $\nu^3$ coefficient as $(\eta_1c_{12}^2+\eta_2c_{12}c_{44}+\eta_3c_{44}^2)/[9375\,c_{44}^2(c_{12}+2c_{44})^2]$. The self-consistent equation gives $(\eta_1,\eta_2,\eta_3)=(54,228,334)$. At the Bourret level the displacement formulation gives $(45,180,270)$ and the energy formulation gives $(56.25,232.5,330)$. This explains why the energy formulation follows the self-consistent velocity closely.

\subsection{All orders and self-consistency}
\label{sec:allorders}

With the local closure the series sums to a weighted average over the two eigenvalues. About a fixed reference medium with shear modulus $G_0$ the sum is identical to the comparison-material expression of Walpole \cite{Walpole},
\begin{equation}
\mu_{\mathrm{eff}}=\frac12\left[\frac{2/5}{2\mu^*+c_{11}-c_{12}}+\frac{3/5}{2\mu^*+2c_{44}}\right]^{-1}-\mu^*,\qquad \mu^*=\frac{1}{2p(G_0)}-G_0 ,
\label{eq:walpole}
\end{equation}
where $\mu^*$ is the shear part of Hill's overall constraint tensor \cite{Hill1965} for the reference medium. Walpole proved that this expression is an upper bound when the comparison medium is stiffer than the crystal in every orientation and a lower bound when it is softer, which reproduces the Hashin--Shtrikman bounds \cite{HS1962} when $G_0$ is the larger or the smaller of the two crystal shear moduli. Applied repeatedly, with each result used as the next reference, Eq.~\eqref{eq:walpole} generates the hierarchy of bounds described by Kube and de Jong \cite{KubeDeJong}. An infinitely stiff or infinitely soft reference returns the Voigt and Reuss averages. These in turn give the third-order bounds of Dederichs and Zeller~\cite{DederichsZeller}, Eq.~(39) of Ref.~\cite{Kroner}. For cubic crystallites, whose shear eigenvalue takes only two values, the third-order bound and the all-orders local sum coincide. Further iterations converge to the self-consistent modulus from above and from below. For lithium the upper sequence is 6.18, 4.60, 4.37, 4.33, \dots\ and the lower one 2.26, 3.79, 4.22, 4.30, \dots, both tending to 4.32 GPa. The Hashin--Shtrikman bounds are 4.92 and 3.21 GPa. Taking the comparison medium to be the effective medium itself is the self-consistent method of Hershey and Kr\"oner, which Walpole showed always lies inside the bounds. With $G_0=G$ the condition becomes
\begin{equation}
\frac25\,\frac{c_{11}-c_{12}-2G}{1+\tilde p(G)\,(c_{11}-c_{12}-2G)}+\frac35\,\frac{2c_{44}-2G}{1+\tilde p(G)\,(2c_{44}-2G)}=0 .
\label{eq:cpa}
\end{equation}
At zero frequency the numerator of Eq.~\eqref{eq:cpa} is the cubic \eqref{eq:KT} times a factor that does not vanish, so Eq.~\eqref{eq:cpa} is the self-consistent equation exactly. It is Eq.~(43) of Ref.~\cite{Kroner} and Eq.~(37) of Ref.~\cite{Walpole} written for cubic crystallites. It is also the condition of vanishing mean single-grain scattering that Gubernatis and Krumhansl derived for the static moduli of polycrystals \cite{GubernatisKrumhansl}. Berryman obtained the self-consistent moduli of composites with spherical inclusions from the analogous condition that the long-wavelength scattered field vanish on average \cite{Berryman1980}. In the form of Eq.~\eqref{eq:walpole}, the Rayleigh-limit generalization amounts to a complex constraint modulus $\mu^*=1/2\tilde p(G)-G$. At low frequency its root is complex and gives, through $k_T=\omega\sqrt{\rho/G}$ and $k_L=\omega\sqrt{\rho/(K_b+4G/3)}$, a self-consistent Rayleigh velocity and attenuation. Table~\ref{tab:static} compares static shear moduli, including the sums of Eq.~\eqref{eq:walpole} about the Voigt and bare reference media.

Equation~\eqref{eq:cpa} has the form of the long-wave limit of the dynamic self-consistent scheme of Sabina and Willis for polycrystals \cite{SabinaWillis1993,WillisCISM}, which embeds each grain as a sphere of given radius $a_s$ in the effective medium. Kanaun treated all frequencies with the same condition \cite{Kanaun1996,KanaunLevin}. The frequency-dependent polarization tensor of Ref.~\cite{WillisCISM} reduces to $\tilde p$ at low frequency when $a_s^3=6\ell^3$. Here Eq.~\eqref{eq:cpa} follows from the scattering series within the local closure. The two-point correlation function fixes the grain size that enters, which is the sphere whose volume equals the effective grain volume. A reference medium that is self-consistent at finite frequency is also the idea of the coherent potential approximation \cite{Soven} and of the nonlinear approximation of the Dyson equation \cite{TsangKongBook}.

Two simpler closures keep the reference static. Inserting a self-consistent reference medium into the second-order attenuation formula \cite{KubeTurner,KubeTurnerWM} corresponds, in the present notation, to truncating the local series at second order about the static self-consistent reference. The strong-fluctuation theory of Zhuck and Lakhtakia \cite{ZhuckLakhtakia} also uses the static self-consistent medium but sums the single-grain series. The attenuation then follows from one further term of second order in the summed fluctuation. Their worked example is a matrix with inclusions. Specialized to cubic crystallites, their general result gives
\begin{equation}
\mu=G-\tfrac12\left[\tilde p(G)-p(G)\right]\avg{t^2},\qquad t=\frac{\lambda-2G}{1+p(G)\,(\lambda-2G)},
\label{eq:sft}
\end{equation}
where $G$ is the static self-consistent modulus and the average is over the two shear eigenvalues $\lambda$. Linearizing Eq.~\eqref{eq:cpa} about its static root gives the same correction divided by $1+(p^2+\tfrac12p')\avg{t^2}$, with $p'=\dd p/\dd G$. This factor is the effect of letting the reference become complex. It ranges from 1.00 for aluminum to 0.81 for lithium. Reference~\cite{ZhuckLakhtakia} names a reference medium that is self-consistent at finite frequency as a possible extension. The three closures are compared with the FE data in Section~\ref{sec:scfe}.

\begin{table}[t]
\centering
\caption{Static shear modulus (GPa). ``$+$\,3rd'' adds Eq.~\eqref{eq:d3} or \eqref{eq:e3}. ``Red.''\ and ``Full'' are the reduced and full relations. ``All orders'' is the single-grain sum about a fixed reference medium, Eq.~\eqref{eq:walpole}, with the Voigt medium or the bare medium of the energy formulation as reference. ``SC'' is the self-consistent modulus. The single-crystal constants $(c_{11},c_{12},c_{44})$ in GPa are $(169.6,\,122.4,\,74.0)$ for Cu and $(25.8,\,3.7,\,2.8)$ for RbI. The others are as in Table~\ref{tab:const}.}
\label{tab:static}
\small\setlength{\tabcolsep}{4pt}
\begin{tabular}{lrrrrrrrrr}
\toprule
 & & \multicolumn{2}{c}{Displacement} & \multicolumn{3}{c}{Energy} & \multicolumn{2}{c}{All orders} & \\
\cmidrule(lr){3-4}\cmidrule(lr){5-7}\cmidrule(lr){8-9}
 & Voigt & Bourret & $+$\,3rd & Red. & Full & $+$\,3rd & Voigt & Bare & SC\\
\midrule
Al & 26.420 & 26.294 & 26.292 & 26.291 & 26.292 & 26.292 & 26.292 & 26.292 & 26.292\\
Fe & 82.000 & 75.505 & 74.988 & 74.549 & 74.723 & 74.580 & 74.943 & 74.786 & 74.638\\
Cu & 53.840 & 48.536 & 48.071 & 47.574 & 47.763 & 47.620 & 48.026 & 47.846 & 47.686\\
Li & 6.180 & 4.813 & 4.631 & 4.228 & 4.397 & 4.248 & 4.603 & 4.462 & 4.323\\
RbI & 6.100 & 4.802 & 4.972 & 4.846 & 4.914 & 4.839 & 4.952 & 4.905 & 4.857\\
\bottomrule
\end{tabular}
\end{table}

\subsection{Low-frequency limits and the static bounds}
\label{sec:bounds}

Stanke and Kino compared the low-frequency limit of their unified theory with the Voigt and Reuss averages and the Hashin--Shtrikman bounds (their Table~II) and found that it lies between the bounds, close to the upper one for iron \cite{StankeKino}. The Rayleigh formulas of Section~\ref{sec:asym} reproduce the entries of that table for iron to within two units in the last digit and Table~\ref{tab:SKII} extends it. The bounds and the self-consistent values in the table follow from Eq.~\eqref{eq:walpole}. Reference~\cite{KubeDeJong} gives the corresponding bounds and self-consistent estimates for crystallites of any symmetry. The displacement formulation in the Bourret approximation, which is their unified theory, lies 89\% of the way from the lower to the upper bound in shear modulus for iron and 94\% for lithium. For $A<1$ it lies near the lower bound instead (29\% for RbI). The self-consistent modulus lies near the middle of the interval, at 62\% for iron and 65\% for lithium. The energy formulation moves the Bourret limit to 59--69\% for these two metals and the all-orders sum with a self-consistent reference, Eq.~\eqref{eq:cpa}, reaches the self-consistent value exactly. A scan over Zener ratios from $10^{-4}$ to $10^{4}$ and ratios of bulk modulus to $c_{44}$ from $0.01$ to $100$ shows where each limit can fall. The Bourret limit of the displacement formulation never leaves the Hashin--Shtrikman interval, but it stays near one end of it. It lies between 81\% and 97\% of the way to the upper bound for $A\ge2$, approaching the bound as the anisotropy grows. For $A\le0.5$ it lies between 13\% and 51\%. The full relation of the energy formulation stays between 35\% and 71\% throughout, close to the self-consistent value. The reduced relation behaves differently. For $A$ below about $0.005$ to $0.08$, depending on the bulk modulus, its static shear modulus falls below the lower bound and eventually becomes negative. The fourth-order remainder dropped in the reduced relation is therefore needed at extreme anisotropy and the full relation should be used.

The dynamic theory and the static self-consistent estimate are thus two limits of one equation. Equation~\eqref{eq:cpa} reduces to the Hershey--Kr\"oner equation at zero frequency and gives the Rayleigh attenuation at the next order in frequency.

\begin{table}[t]
\centering
\caption{Low-frequency limits of the phase velocity (km/s) of longitudinal ($L$) and shear ($T$) waves, extending Table~II of Ref.~\cite{StankeKino}. H--S denotes the Hashin--Shtrikman bounds, SC the self-consistent value and En.\ the energy formulation. ``Displ.'' is the Bourret limit of the displacement formulation, the unified theory of Ref.~\cite{StankeKino}.}
\label{tab:SKII}
\footnotesize\setlength{\tabcolsep}{4pt}
\begin{tabular}{@{}lrrrrrrrr@{}}
\toprule
 & Reuss & H--S low & En., red. & SC & En., full & Displ. & H--S up & Voigt\\
\midrule
Fe, $L$ & 5.6619 & 5.7640 & 5.7918 & 5.7931 & 5.7944 & 5.8058 & 5.8108 & 5.8999\\
Fe, $T$ & 2.8928 & 3.0403 & 3.0797 & 3.0815 & 3.0833 & 3.0994 & 3.1063 & 3.2299\\
Li, $L$ & 5.301 & 5.522 & 5.747 & 5.768 & 5.784 & 5.873 & 5.896 & 6.157\\
Li, $T$ & 2.055 & 2.453 & 2.814 & 2.845 & 2.870 & 3.002 & 3.036 & 3.402\\
\bottomrule
\end{tabular}
\end{table}

\subsection{Fourth order and a classification by participation}
\label{sec:fourth}

Expanding Eq.~\eqref{eq:cpa} at zero frequency,
\begin{equation}
\mu_{\mathrm{eff}}=\Co_{44}-\frac p2\,m_2+\frac{p^2}{2}\,m_3-\frac{p^3}{2}\left(m_4-2m_2^2\right)+\frac{p\,p'}{4}\,m_2^2+O(\nu^5).
\label{eq:four}
\end{equation}
The single-grain series about a fixed Voigt reference has $-(p^3/2)(m_4-m_2^2)$ at fourth order and no $p'$ term. Through third order only single-grain terms participate. At fourth order self-consistency adds $(p^3/2)m_2^2+(p\,p'/4)m_2^2$. Algebraically both come from the shift of the reference, $G-\Co_{44}=-\tfrac12pm_2+O(\nu^3)$, inside Eq.~\eqref{eq:cpa}. Expanding $p(G)$ in the second-order term gives the $p'$ term and the shift of the centered fluctuation $\lambda-2G$ in the second- and third-order terms changes $m_4-m_2^2$ into $m_4-2m_2^2$. In diagrammatic terms these added terms have the form of a nested two-grain contribution, in which the Bourret correction of a second grain dresses the propagator seen by the first. Summed over all positions of the second grain it changes Hill's tensor (the $p'$ term) and excluding the first grain's own volume gives the $p^3m_2^2$ term. The algebraic origin of the two terms is exact. Their diagrammatic assignment is an interpretation that we have not derived from the dynamic self-energy integrals. It suggests the classification of Table~\ref{tab:basis}. The last two classes measure the error of the self-consistent equation itself.

\begin{table}[t]
\centering
\caption{Proposed classes of self-energy terms, their participation in the self-consistent result, and the order in the fluctuation at which each first appears.}
\label{tab:basis}
\small
\begin{tabular}{@{}>{\raggedright\arraybackslash}p{0.52\textwidth}>{\raggedright\arraybackslash}p{0.28\textwidth}>{\raggedright\arraybackslash}p{0.13\textwidth}@{}}
\toprule
Class & Participates & First order\\
\midrule
Single-grain, local: all fluctuations in one grain, linked by the local part of the propagator & Yes & 2, 3, 4, \dots\\
Nested two-grain: another grain's correction dresses the propagator & Yes (self-consistency) & 4\\
Crossed two-grain: scattering alternates between two grains & No & 4\\
Non-local within a grain: shape dependent, zero for a sphere & No & 3\\
\bottomrule
\end{tabular}
\end{table}

The TOSA of Roy and Kube \cite{RoyKube} adds the nested and crossed diagrams of Fig.~\ref{fig:diagrams}(b) with Gaussian statistics. Evaluated in closed form from their Eq.~(95), its contribution is small in the Rayleigh limit. It is 0.06\% of the Bourret term in the real part and 0.13\% in the imaginary part for iron. For lithium the shares are 0.17\% and 0.36\%. This is consistent with their observation that TOSA converges to the Bourret result at low frequency. For iron the static shear corrections are $-6.50$ GPa (Bourret, $-6.495$ unrounded), $-0.52$ (single-grain third order), $-0.26$ (self-consistent fourth order, net) and $-0.004$ (TOSA). The terms that carry the self-consistent result in the Rayleigh limit are therefore not supplied by the fourth-order terms with Gaussian statistics. The third-order single-grain term needs a three-point moment, which vanishes for a Gaussian field. At fourth order the Gaussian factorization replaces the single-grain weight $m_4-m_2^2$ by $2m_2^2$. For cubic grains $m_4=\tfrac76m_2^2$, so $m_4-m_2^2=\tfrac16m_2^2$ and the Gaussian weight is twelve times too large. At higher frequency the TOSA terms are not small \cite{RoyKube}.

\subsection{Rayleigh attenuation and the self-consistent sum}
\label{sec:scfe}

\begin{figure}[t]
\centering
\includegraphics{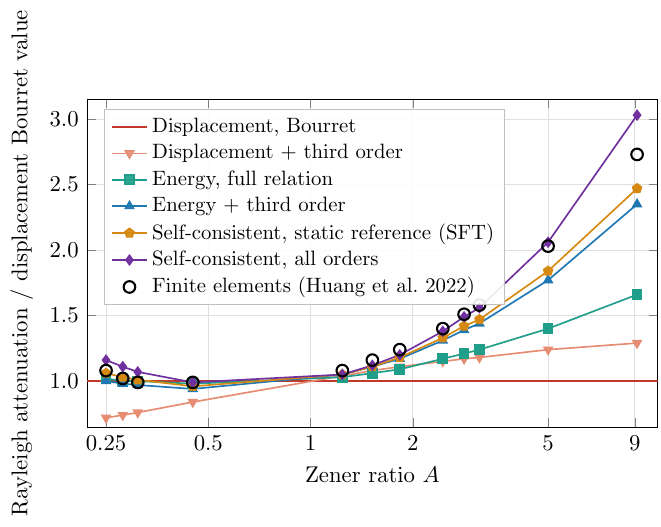}
\caption{Longitudinal Rayleigh attenuation relative to the displacement Bourret value, against the Zener ratio, for the twelve materials of Ref.~\cite{Huang2022}.}
\label{fig:ray}
\end{figure}

Table~\ref{tab:ray} and Fig.~\ref{fig:ray} compare the Rayleigh attenuations of this section with the FE attenuation at the two lowest simulated frequencies, using the data and correlation function of Section~\ref{sec:fe}, both divided by the displacement Bourret value. The self-consistent sum, Eq.~\eqref{eq:cpa}, is within 4\% of FE for $1\le A\le5$, where the Bourret approximation is low by up to a factor of two. It overshoots by 11\% for lithium and by up to 9\% for the rubidium halides. For our simulations of lithium (Section~\ref{sec:lifd}) the same ratio, averaged over the six bins between 0.40 and 0.91, is 2.67 against 2.73 for FE, which makes the overshoot 13\%.

Summing to all orders about the Voigt medium without self-consistency gives far less attenuation than FE. Conversely, truncating the local series at second order about the static self-consistent reference gives ratios of 1.36 for copper, 1.75 for $A=5$, 2.55 for lithium and 1.81 for RbI. The corresponding FE values are 1.58, 2.03, 2.73 and 1.08. The truncation is therefore close for lithium, low for moderate anisotropy and far too high for $A<1$. Both the summation and the self-consistency are needed. The strong-fluctuation result, Eq.~\eqref{eq:sft}, has both but keeps the reference static. It is low by 3 to 10\% for $1<A\le5$, where Eq.~\eqref{eq:cpa} is within 4\%. For lithium it is 10\% low, where Eq.~\eqref{eq:cpa} is 11\% high. For $A<1$ it is within 4\% of FE and closer than Eq.~\eqref{eq:cpa}. Making the reference self-consistent at finite frequency therefore improves the attenuation for moderate anisotropy with $A>1$ and not for $A<1$.

The approximate models of Ref.~\cite{HRLappraise} correct the attenuation in proportion to the velocity correction, which lowers the attenuation when the velocity coefficient is negative. Their authors report that the models then perform worse than the standard theory. Table~\ref{tab:ray} shows the reason for $A<1$. The third-order term lowers the Rayleigh attenuation, to 0.72 for RbI, whereas the self-consistent closures raise it to 1.06 and 1.16, against 1.08 for FE. The attenuation correction does not follow the velocity correction when $A<1$.

The quasi-static longitudinal velocity from Eq.~\eqref{eq:cpa} is $-6.32\%$ for lithium and $-4.41\%$ for RbI. The FE values at the lowest simulated frequency are $-6.31\%$ and $-4.41\%$. Those frequencies are $2k_{0L}a=0.44$ and 0.48, where the Bourret relations lie 0.2 to 0.4 percentage points below their zero-frequency limits, so the FE values are not yet quasi-static. With the dispersion of the full relation removed they become $-6.02\%$ and $-4.18\%$, which is 0.30 and 0.23 points above the self-consistent values. For lithium this is visible in the upper left panel of Fig.~\ref{fig:LiFD}, where the FE points follow the full relation, whose limit of $-6.06\%$ lies above the self-consistent marker. Our simulations of Section~\ref{sec:lifd} reach $2k_{0L}a=0.18$, where the remaining dispersion is 0.04 to 0.07 points. Their three lowest bins give $-6.44\%$, $-6.50\%$ and $-6.51\%$ for lithium, or $-6.38\%$, $-6.42\%$ and $-6.42\%$ with the dispersion of the full relation removed. These values lie 0.06 to 0.11 points below the self-consistent value. They are closer to it than to the zero-frequency limits of the reduced and full relations, which are $-6.65\%$ and $-6.06\%$. The two sets of simulations therefore place the quasi-static velocity of lithium within 0.3 points of the self-consistent value, on opposite sides of it, whereas the zero-frequency limit of the displacement relation is 1.7 points above it.

\begin{table}[t]
\centering
\caption{Longitudinal Rayleigh attenuation divided by the displacement Bourret value. Theory columns are ratios in the Rayleigh limit. ``All orders'' is the single-grain sum about a fixed Voigt reference. ``SFT'' is the strong-fluctuation result of Ref.~\cite{ZhuckLakhtakia} specialized to cubic crystallites, Eq.~\eqref{eq:sft}. The FE column is the attenuation at the two lowest frequencies of Ref.~\cite{Huang2022} ($2k_{0L}a$ between 0.40 and 0.91), divided by the attenuation of the root of the displacement relation at the same frequency and averaged over the two.}
\label{tab:ray}
\footnotesize\setlength{\tabcolsep}{4.5pt}
\begin{tabular}{lrrrrrrr}
\toprule
Material & En., full & Displ.\,+\,3rd & En.\,+\,3rd & All orders & SFT & Self-consist. & FE\\
\midrule
Aluminum & 1.03 & 1.04 & 1.05 & 1.04 & 1.05 & 1.05 & 1.08\\
$A=1.5$ & 1.06 & 1.08 & 1.11 & 1.08 & 1.11 & 1.12 & 1.16\\
$A=1.8$ & 1.09 & 1.11 & 1.17 & 1.12 & 1.18 & 1.20 & 1.24\\
$A=2.4$ & 1.17 & 1.15 & 1.31 & 1.17 & 1.33 & 1.38 & 1.40\\
Inconel & 1.21 & 1.17 & 1.39 & 1.20 & 1.42 & 1.49 & 1.51\\
Copper & 1.24 & 1.18 & 1.44 & 1.21 & 1.47 & 1.56 & 1.58\\
$A=5.0$ & 1.40 & 1.24 & 1.77 & 1.28 & 1.84 & 2.06 & 2.03\\
Lithium & 1.66 & 1.29 & 2.35 & 1.36 & 2.47 & 3.03 & 2.73\\
RbF & 0.98 & 0.84 & 0.94 & 0.86 & 0.96 & 0.99 & 0.99\\
RbCl & 1.00 & 0.76 & 0.97 & 0.80 & 1.01 & 1.07 & 0.99\\
RbBr & 1.00 & 0.74 & 0.98 & 0.78 & 1.03 & 1.11 & 1.02\\
RbI & 1.02 & 0.72 & 1.00 & 0.77 & 1.06 & 1.16 & 1.08\\
\bottomrule
\end{tabular}
\end{table}

\section{Discussion}
\label{sec:disc}

The energy formulation still uses the Bourret approximation, but with a different expansion variable. Its expansion parameter is about half that of the displacement formulation (Table~\ref{tab:const}), its reference medium is closer to the self-consistent one, and its full dispersion relation resums one class of terms. These three features account for the improved velocity. According to Section~\ref{sec:sc}, what is still missing is the self-consistency of the reference and the single-grain terms beyond second order, beginning with a third-order term. Because that term is odd in the anisotropy, the standard theory errs in opposite directions for $A>1$ and $A<1$. The elastic scattering factor $Q$ of Ref.~\cite{HRLappraise} is proportional to $\nu^2$, so the difference between the self-consistent and Bourret quasi-static velocities is of order $Q^{3/2}$ near isotropy and not $Q^2$. The quadratic coefficient fitted in Ref.~\cite{HRLappraise} is therefore not a constant. Defined as in that reference, it is 38 for aluminum, 13 for copper and 12 for lithium, and it is negative, between $-1.5$ and $-4.3$, for the rubidium halides. The third-order term gives the order and the sign of the difference. It gives its size within 14\% for aluminum but is 2.7 times too small for lithium and about three times too large for RbI, where the higher single-grain terms and the self-consistency of the reference contribute.

A theory referred to the Voigt average can give the same low-frequency correction because the self-consistent limit belongs to a class of diagrams and not to a formulation, but it needs more of the series. Beyond the Bourret term it requires the single-grain diagrams of Fig.~\ref{fig:diagrams}, which depend on the non-Gaussian moments of the grain stiffness. It also requires the nested diagrams that dress the propagators. The nested diagrams cannot be omitted. Table~\ref{tab:static} shows that the single-grain diagrams summed to all orders about a fixed Voigt reference give the third-order bound of Section~\ref{sec:sc}, not the self-consistent modulus. For lithium they give 4.60 GPa against a self-consistent value of 4.32 GPa. Once the propagators are dressed the effective reference is no longer the Voigt average and the two formulations then agree, since the summed series is the scattering from one grain in the effective medium. The advantage of the energy formulation is that its Bourret result, which uses two-point statistics only, is closer to the self-consistent modulus than the Voigt-referenced single-grain sum carried to infinite order. For lithium the full relation gives 4.40 GPa.

The analysis has several limitations. The local closure of Section~\ref{sec:sc} is exact for the static two-point term and for a single spherical grain. For real grain shapes the third- and higher-order terms also contain non-local parts of the Green's function, weighted by three-point and higher same-grain probabilities. These are Kr\"oner's $\bF$ terms. He showed that the self-consistent tensor lies between the third-order bounds and is exact only for a special distribution of grain shapes \cite{Kroner}, so they are neglected here as an approximation and may be responsible for the overshoot in lithium. Equations~\eqref{eq:pt}--\eqref{eq:four} are Rayleigh-limit results. Extending them to all frequencies amounts to replacing $\tilde p$ by the channel functions of Section~\ref{sec:closed} and requires the same higher-order statistics. Finally, the comparison with simulations is restricted to longitudinal waves. Except for our simulations of lithium it uses a correlation function fitted to microstructures of the same type rather than to the particular realizations simulated. The FE velocities and ours differ for lithium by about 0.5 percentage points below $2k_{0L}a=1$, which is comparable to the difference of 0.7 points between the reduced and full relations there. The continuation of the curves into the geometric regime has no simulations to compare with. The SrMgSn modes were digitized from a published figure.

The construction is not specific to elasticity. The scalar equation $\rho\ddot u=\nabla\!\cdot\!(\kappa\nabla u)$ takes the same first-order form with $\sqrt\kappa$ as the fluctuating variable. For a non-magnetic dielectric, Maxwell's equations do so with the reciprocal of the refractive index. The gain found here does not carry over uniformly. In the static limit of the scalar equation the standard second-order result is $\avg{\kappa}-\avg{\delta\kappa^2}/(3\avg{\kappa})$ and the reduced relation in the root variable gives $\avg{\kappa}-\tfrac43\avg{\chi^2}$, with $\chi=\sqrt\kappa-\avg{\sqrt\kappa}$. For a two-phase medium whose values of $\kappa$ differ by a factor of 10, their largest deviations from the self-consistent value over all volume fractions are 53\% and 7\%, yet the standard result is the closer of the two over more than a third of the volume fractions. Within elasticity, one consequence concerns grain sizing. The Rayleigh attenuation is proportional to the effective grain volume, so a theory whose attenuation is low by a factor $R$ returns a grain size that is too large by $R^{1/3}$. With the FE ratios of Table~\ref{tab:ray} this is 16\% for copper and 40\% for lithium. A bias of the same sign is expected when grain or patch sizes are inferred from seismic attenuation with the standard theory, as has been done for iron in Earth's uppermost inner core \cite{CalvetMargerin2008}.

\section{Conclusions}

Posing polycrystal scattering in an energy formulation, with the square root of the stiffness as the fluctuating quantity, gives closed-form dispersion relations that differ from the standard ones by a shifted reference medium, an effective anisotropy and a resummation factor $Q/(1+gQ)$. Without fitted constants, the full relation reproduces published FE phase velocities in the Rayleigh region to 0.2\% or better across Zener ratios from 0.25 to 9. Independent simulations of lithium with a different numerical scheme confirm the low-frequency behavior. Both energy relations are within 0.7\% of either set of simulated velocities, where the displacement relation is off by about 2\%. The Rayleigh limit of every relation is a complex correction to the shear modulus. The Bourret approximation is the second-order term of Kr\"oner's local series. The third-order local term brings both formulations into agreement with the Hershey--Kr\"oner equation through third order in the anisotropy. It is the leading error of the standard theory in the quasi-static velocity, of order 3/2 in the elastic scattering factor and with the sign of the anisotropy. The all-orders sum with a self-consistent reference reproduces that equation exactly and gives a Rayleigh attenuation within 4\% of FE for $1\le A\le5$. The low-frequency limit of the standard theory, by contrast, lies close to a Hashin--Shtrikman bound. The self-consistent equation has the form of the long-wave limit of the dynamic self-consistent scheme of Sabina and Willis \cite{SabinaWillis1993,WillisCISM}, which treats each grain as a sphere. Here it follows from the scattering series within the local closure, with the grain size fixed by the two-point correlation function, and is tested against simulations. The Rayleigh limit depends on the correlation function only through its volume integral and the geometric limit only through its slope at the origin. The comparison also yields a classification of self-energy terms by participation in the self-consistent result and identifies the crossed two-grain and non-local single-grain terms as the remaining error.

\section*{CRediT authorship contribution statement}

\textbf{Christopher M. Kube:} Conceptualization, Methodology, Formal analysis, Writing -- original draft, Writing -- review \& editing, Supervision. \textbf{Nathan A. Leo:} Conceptualization, Methodology, Software, Formal analysis. \textbf{Ricardo A. Lebensohn:} Conceptualization, Writing -- review \& editing, Supervision.

\section*{Declaration of competing interest}

The authors declare that they have no known competing financial interests or personal relationships that could have appeared to influence the work reported in this paper.

\section*{Declaration of generative AI and AI-assisted technologies in the writing process}

During the preparation of this work the authors used Claude Fable 5.2 (Anthropic) to write and run code that evaluates the dispersion relations and produces the figures, to check the equations, tables and quoted numbers against independent numerical calculations, and to review and edit the text for clarity and consistency. After using this tool, the authors reviewed and edited the content as needed and take full responsibility for the content of the published article.

\section*{Acknowledgments}

This material stemmed from work supported by the National Science Foundation, United States under Grant Number 2225215. Any opinions, findings, and conclusions or recommendations expressed in this material are those of the authors and do not necessarily reflect the views of the National Science Foundation, United States. The work was inspired during a three-month visit of C.M.K. and N.A.L. to Los Alamos National Laboratory with support from the Distinguished Faculty Scholar program of the Institute for Materials Science. This support is gratefully acknowledged.

\appendix
\setcounter{table}{0}
\renewcommand{\theHtable}{\Alph{section}.\arabic{table}}

\section{Explicit form of the Hamiltonian}
\label{app:ham}

This appendix collects the operators of Sections~\ref{sec:energy} and~\ref{sec:Bourret} in explicit form. Density is absorbed into the units as in the main text.

\subsection{Root stiffness of a cubic crystallite}

Let $a_{in}$ be the direction cosines of the crystal axes $n=1,2,3$ of a grain and $N_{ijkl}=\sum_n a_{in}a_{jn}a_{kn}a_{ln}$. The stiffness and its square root are
\begin{align}
C_{ijkl}&=c_{12}\,\delta_{ij}\delta_{kl}+c_{44}\,(\delta_{ik}\delta_{jl}+\delta_{il}\delta_{jk})+\nu\,N_{ijkl},\\
\Lam_{ijkl}&=\ell_{12}\,\delta_{ij}\delta_{kl}+\ell_{44}\,(\delta_{ik}\delta_{jl}+\delta_{il}\delta_{jk})+\nuL\,N_{ijkl},
\end{align}
with $\ell_{12}=(\sqrt{3K_b}-b)/3$, $\ell_{44}=c/2$ and $\nuL=b-c$ in terms of the quantities of Eq.~\eqref{eq:eigs}. Since $\avg{N_{ijkl}}=\tfrac15(\delta_{ij}\delta_{kl}+\delta_{ik}\delta_{jl}+\delta_{il}\delta_{jk})$ for uniformly distributed orientations,
\begin{equation}
\begin{gathered}
\Lam^\circ_{ijkl}=\lambda_\Lambda\,\delta_{ij}\delta_{kl}+m\,(\delta_{ik}\delta_{jl}+\delta_{il}\delta_{jk}),\\
\lambda_\Lambda=\ell_{12}+\tfrac15\nuL,\qquad m=\ell_{44}+\tfrac15\nuL=\tfrac{1}{10}(2b+3c).
\end{gathered}
\end{equation}
The fluctuation is
\begin{equation}
\chi_{ijkl}(\mathbf x)=\nuL\left[N_{ijkl}(\mathbf x)-\tfrac15(\delta_{ij}\delta_{kl}+\delta_{ik}\delta_{jl}+\delta_{il}\delta_{jk})\right].
\label{eq:chi}
\end{equation}
It is symmetric in each index pair and under exchange of the pairs and $\chi_{iikl}=0$. Note that $3\lambda_\Lambda+2m=\sqrt{3K_b}$.

\subsection{Real-space operators}

With $\bH=\bH^\circ+\bV$ acting on $\bq=(v_i,\tau_{ij})$,
\begin{align}
(\bH^\circ \bq)_{v_i}&=\ii\left[\lambda_\Lambda\,\partial_i\tau_{kk}+2m\,\partial_j\tau_{ij}\right],\nonumber\\
(\bH^\circ \bq)_{\tau_{ij}}&=\ii\left[\lambda_\Lambda\,\delta_{ij}\,\partial_kv_k+m\,(\partial_iv_j+\partial_jv_i)\right],\\
(\bV\bq)_{v_i}&=\ii\,\partial_j\!\left[\chi_{ijkl}(\mathbf x)\,\tau_{kl}\right],\nonumber\\
(\bV\bq)_{\tau_{ij}}&=\ii\,\chi_{ijkl}(\mathbf x)\,\partial_lv_k .\label{eq:hv}
\end{align}
Both are Hermitian in the inner product of Section~\ref{sec:gov}. $\bH^\circ$ is the generator for a homogeneous isotropic medium with Lam\'e-type root constants $\lambda_\Lambda$ and $m$. The perturbation $\bV$ is linear in $\bchi$ and of first order in the gradient. The conserved energy is $\tfrac12\int\dd^3x\,(v_iv_i+\tau_{ij}\tau_{ij})$.

\subsection{Fourier representation}

For fields proportional to $\exp(\ii\mathbf p\cdot\mathbf x)$,
\begin{equation}
\begin{aligned}
(\bH^\circ \bq)_{v_i}&=-\left[\lambda_\Lambda\,p_i\tau_{kk}+2m\,p_j\tau_{ij}\right],\\
(\bH^\circ \bq)_{\tau_{ij}}&=-\left[\lambda_\Lambda\,\delta_{ij}\,p_kv_k+m\,(p_iv_j+p_jv_i)\right],
\end{aligned}
\end{equation}
that is, $B^\circ_{i,kl}(\mathbf p)=-p_j\Lam^\circ_{ijkl}$. The perturbation couples wave vectors through the transform $\tilde{\bchi}(\mathbf q)=\int\dd^3x\,\bchi(\mathbf x)\,\mathrm e^{-\ii\mathbf q\cdot\mathbf x}$, so that
\begin{equation}
V_{v_i,\tau_{kl}}(\mathbf p,\mathbf p')=-p_j\,\tilde\chi_{ijkl}(\mathbf p-\mathbf p'),\qquad
V_{\tau_{ij},v_k}(\mathbf p,\mathbf p')=-\tilde\chi_{ijkl}(\mathbf p-\mathbf p')\,p'_l ,
\end{equation}
with $\bV_{vv}=\bV_{\tau\tau}=\mathbf 0$.

To write $\bH^\circ(\mathbf p)$ as a matrix, take $\mathbf p=p\hat{\mathbf z}$ and the orthonormal stress basis
\begin{equation}
\begin{aligned}
\mathbf e_1&=\tfrac{1}{\sqrt3}\bI, & \mathbf e_2&=\tfrac{1}{\sqrt6}(2\hat{\mathbf z}\hat{\mathbf z}-\hat{\mathbf x}\hat{\mathbf x}-\hat{\mathbf y}\hat{\mathbf y}), & \mathbf e_3&=\tfrac{1}{\sqrt2}(\hat{\mathbf x}\hat{\mathbf x}-\hat{\mathbf y}\hat{\mathbf y}),\\
\mathbf e_4&=\tfrac{1}{\sqrt2}(\hat{\mathbf y}\hat{\mathbf z}+\hat{\mathbf z}\hat{\mathbf y}), & \mathbf e_5&=\tfrac{1}{\sqrt2}(\hat{\mathbf x}\hat{\mathbf z}+\hat{\mathbf z}\hat{\mathbf x}), & \mathbf e_6&=\tfrac{1}{\sqrt2}(\hat{\mathbf x}\hat{\mathbf y}+\hat{\mathbf y}\hat{\mathbf x}),
\end{aligned}
\end{equation}
with components $\tau_A=\mathbf e_A\!:\!\btau$. In the ordering $(v_x,v_y,v_z;\tau_1,\dots,\tau_6)$,
\begin{equation}
\setlength{\arraycolsep}{3pt}
\bH^\circ(p\hat{\mathbf z})=\begin{pmatrix}\mathbf 0&\bB^\circ\\ \bB^{\circ T}&\mathbf 0\end{pmatrix},\quad
\bB^\circ=-p\begin{pmatrix}
0&0&0&0&\sqrt2\,m&0\\
0&0&0&\sqrt2\,m&0&0\\
\sqrt{K_b}&\sqrt{8/3}\;m&0&0&0&0
\end{pmatrix}.
\label{eq:H0matrix}
\end{equation}
The transverse velocities couple to one shear stress each, with strength $\sqrt2\,mp=\bar c_Tp$. The longitudinal velocity couples to the dilatation $\mathbf e_1$ and the axial deviator $\mathbf e_2$, with $(K_b+8m^2/3)\,p^2=\bar c_L^{\,2}p^2$.

\subsection{Bare modes and resolvent}

$\bH^\circ(\mathbf p)$ has eigenvalues $\pm\bar c_Lp$ (each once), $\pm\bar c_Tp$ (each twice, for the two transverse polarizations) and $0$ (three times). For a general direction $\hat{\mathbf p}$ and a unit vector $\hat{\mathbf e}\perp\hat{\mathbf p}$ the normalized propagating eigenvectors are
\begin{equation}
|L\pm\rangle=\frac{1}{\sqrt2}\begin{pmatrix}\hat{\mathbf p}\\[2pt] \mp\,\bLam^\circ\!:\!\hat{\mathbf p}\hat{\mathbf p}/\bar c_L\end{pmatrix},\qquad
|T\pm,\hat{\mathbf e}\rangle=\frac{1}{\sqrt2}\begin{pmatrix}\hat{\mathbf e}\\[2pt] \mp\,m\,(\hat{\mathbf e}\hat{\mathbf p}+\hat{\mathbf p}\hat{\mathbf e})/\bar c_T\end{pmatrix},
\end{equation}
where $\bLam^\circ\!:\!\hat{\mathbf p}\hat{\mathbf p}=\lambda_\Lambda\bI+2m\,\hat{\mathbf p}\hat{\mathbf p}$ and the upper sign is the wave travelling along $+\hat{\mathbf p}$. The zero modes have $\mathbf v=\mathbf 0$ and a stress with $\bLam^\circ\!:\!\btau\cdot\hat{\mathbf p}=\mathbf 0$. These are the non-propagating stresses of Section~\ref{sec:Bourret}. In the basis of Eq.~\eqref{eq:H0matrix} they are $\mathbf e_3$, $\mathbf e_6$ and the combination of $\mathbf e_1$ and $\mathbf e_2$ orthogonal to $(\sqrt{K_b},\sqrt{8/3}\,m)$. The bare resolvent is
\begin{equation}
\boldsymbol{\mathcal G}^\circ_\omega(\mathbf p)=\sum_{a}\frac{|a\rangle\langle a|}{\omega-\epsilon_a\bar c_ap}+\frac{\mathsf P_0}{\omega},\qquad
\boldsymbol{\mathcal G}^\circ_\omega=\begin{pmatrix}\omega\,\bar{\mathbf g}&\bar{\mathbf g}\,\bB^\circ\\ \bB^{\circ\dagger}\bar{\mathbf g}&\omega^{-1}\!\left(\bI+\bB^{\circ\dagger}\bar{\mathbf g}\bB^\circ\right)\end{pmatrix},
\end{equation}
where the sum runs over the six propagating modes with $\epsilon_a=\pm1$, $\mathsf P_0$ projects on the zero modes, and $\bar{\mathbf g}=(\omega^2\bI-\bB^\circ \bB^{\circ\dagger})^{-1}=\hat{\mathbf p}\hat{\mathbf p}\,(\omega^2-p^2\bar c_L^{\,2})^{-1}+(\bI-\hat{\mathbf p}\hat{\mathbf p})\,(\omega^2-p^2\bar c_T^{\,2})^{-1}$.

Between forward modes $a$ at $\mathbf p$ and $c$ at $\mathbf s$, with polarizations $\hat{\mathbf u}^a$ and $\hat{\mathbf u}^c$, the matrix element of $\bV$ is
\begin{equation}
\langle c,\mathbf s|\bV|a,\mathbf p\rangle=m\left(\frac{s}{\bar c_a}+\frac{p}{\bar c_c}\right)\tilde\chi_{ijkl}(\mathbf s-\mathbf p)\,\hat u^c_i\hat s_j\hat u^a_k\hat p_l.
\end{equation}
On the energy shell, $p=\omega/\bar c_a$ and $s=\omega/\bar c_c$, this is the scattering
amplitude $(2m\omega/\bar c_a\bar c_c)\,\tilde\chi_{ijkl}\hat u^c_i\hat s_j\hat u^a_k\hat p_l$,
which is first order in frequency, compared with
$(\omega^2/c_ac_c)\,\tilde\gamma_{ijkl}\hat u^c_i\hat s_j\hat u^a_k\hat p_l$ in the
displacement formulation, with $\boldsymbol\gamma=\bC-\avg{\bC}$.

\subsection{Statistics and the Bourret self-energy}

The fluctuation is uncorrelated between grains, so
\begin{equation}
\begin{aligned}
\avg{\chi_{ijkl}(\mathbf x)\,\chi_{\alpha\beta\gamma\delta}(\mathbf x')}&=\Xi^{\alpha\beta\gamma\delta}_{ijkl}\,W(|\mathbf x-\mathbf x'|),\\
\Xi^{\alpha\beta\gamma\delta}_{ijkl}&=\nuL^2\left[\avg{N_{ijkl}N_{\alpha\beta\gamma\delta}}-\avg{N_{ijkl}}\avg{N_{\alpha\beta\gamma\delta}}\right],
\end{aligned}
\label{eq:cov}
\end{equation}
where $W$ is the probability that two points lie in the same grain and $\bXi$ is the covariance tensor of Weaver \cite{Weaver} with $\nu$ replaced by $\nuL$. Let $\tilde W(\mathbf q)=(2\pi)^{-3}\int\dd^3r\,W(r)\,\mathrm e^{-\ii\mathbf q\cdot\mathbf r}$, which is $\ell^3/[\pi^2(1+q^2\ell^2)^2]$ for $W=\exp(-r/\ell)$. The blocks of $\bsM=\avg{\bV\boldsymbol{\mathcal G}^\circ \bV}$ are then
\begin{align}
(\bsM_{vv})_{i\alpha}(\mathbf p)&=p_jp_\beta\int\dd^3s\,\tilde W(\mathbf p-\mathbf s)\,\Xi^{\gamma\delta\alpha\beta}_{ijkl}\left[\boldsymbol{\mathcal G}^\circ_{\tau\tau}(\mathbf s)\right]_{kl,\gamma\delta},\label{eq:conv1}\\
(\bsM_{v\tau})_{i,\alpha\beta}(\mathbf p)&=p_j\int\dd^3s\,\tilde W(\mathbf p-\mathbf s)\,\Xi^{\gamma\delta\alpha\beta}_{ijkl}\left[\boldsymbol{\mathcal G}^\circ_{\tau v}(\mathbf s)\right]_{kl,\gamma}s_\delta,\label{eq:conv2}\\
(\bsM_{\tau\tau})_{ij,\alpha\beta}(\mathbf p)&=\int\dd^3s\,\tilde W(\mathbf p-\mathbf s)\,\Xi^{\gamma\delta\alpha\beta}_{ijkl}\,s_ls_\delta\left[\boldsymbol{\mathcal G}^\circ_{vv}(\mathbf s)\right]_{k\gamma},\label{eq:conv3}
\end{align}
and $\bsM_{\tau v}=\bsM_{v\tau}^{\,T}$. Inserting the blocks of $\boldsymbol{\mathcal G}^\circ$ and using $\bLam^\circ\!:\!\bchi=2m\bchi$ reduces all three to a single kernel $\bX$, Eq.~\eqref{eq:Xblocks} of~\ref{app:full}. The block $\bsM_{vv}$ also contains a local term, which comes from the identity $\bI$ in $\boldsymbol{\mathcal G}^\circ_{\tau\tau}$. It is $(p_jp_\beta/\omega)\avg{\chi_{ijkl}\chi_{kl\alpha\beta}}$, where the average is the difference between the Voigt and bare stiffnesses, Eq.~\eqref{eq:Cexp},
\begin{equation}
\begin{aligned}
\avg{\chi_{ijkl}\chi_{kl\alpha\beta}}&=\frac{\nuL^2}{25}\left[3\,(\delta_{i\alpha}\delta_{j\beta}+\delta_{i\beta}\delta_{j\alpha})-2\,\delta_{ij}\delta_{\alpha\beta}\right],\\
p_jp_\beta\avg{\chi_{ijkl}\chi_{kl\alpha\beta}}&=\frac{\nuL^2}{25}\left[3p^2\delta_{i\alpha}+p_ip_\alpha\right],
\end{aligned}
\label{eq:covprod}
\end{equation}
which gives $\tfrac{4}{25}\nuL^2p^2$ for longitudinal and $\tfrac{3}{25}\nuL^2p^2$ for transverse polarization and so restores the Voigt speeds.

\section{Collapse of the nine-component determinant}
\label{app:full}

With $W$ and $\tilde W$ as in~\ref{app:ham}, every block of the Bourret
self-energy enters through the tensor moment
\begin{equation}
\mathcal T_{k\gamma l\delta}(\mathbf p)=\int\dd^3s\,\tilde W(\mathbf p-\mathbf s)\,s^2\,
\hat s_k\hat s_\gamma\,\bar g_{l\delta}(\mathbf s),\qquad
\bar{\mathbf g}=\hat{\mathbf s}\hat{\mathbf s}\,\bar g^{L}+(\bI-\hat{\mathbf s}\hat{\mathbf s})\,\bar g^{T},
\end{equation}
with $\bar g^{a}=(\omega^2-s^2\bar c_a^{\,2})^{-1}$. With $\mu=\hat{\mathbf s}\cdot\hat{\mathbf p}$,
the scalar moments $J^a_{2n}=\int\dd^3s\,\tilde W s^2\bar g^a\mu^{2n}$, $n=0,1,2$, equal
$-(1/\bar c_a^{\,2})(P+F_n)$ with $F_0=1$, where $P$, $F_1$ and $F_2$ are the functions of
Section~\ref{sec:closed} evaluated at $x=p\ell$ and $x_0=\omega\ell/\bar c_a$. The
second-rank moment is
$\int\dd^3s\,\tilde Ws^2\bar g^a\,\hat{\mathbf s}\hat{\mathbf s}
=\tfrac12(J_0^a-J_2^a)\bI+\tfrac12(3J_2^a-J_0^a)\hat{\mathbf p}\hat{\mathbf p}$ and the
fully symmetric fourth-rank moment
$\int\dd^3s\,\tilde Ws^2\bar g^a\,\hat{\mathbf s}\hat{\mathbf s}\hat{\mathbf s}\hat{\mathbf s}$
is $t_1^a\mathbf S^{(4)}+t_2^a\mathbf S^{(6)}+t_3^a\,\hat{\mathbf p}\hat{\mathbf p}\hat{\mathbf p}\hat{\mathbf p}$
with $t_1^a=\tfrac18(J_0^a-2J_2^a+J_4^a)$, $t_2^a=\tfrac12(J_2^a-J_4^a)-t_1^a$ and
$t_3^a=J_4^a-3t_1^a-6t_2^a$. Here
$S^{(4)}_{k\gamma l\delta}=\delta_{k\gamma}\delta_{l\delta}+\delta_{kl}\delta_{\gamma\delta}+\delta_{k\delta}\delta_{\gamma l}$
and $\mathbf S^{(6)}$ is the sum of the six distinct products of the form
$\delta_{k\gamma}\hat p_l\hat p_\delta$.

\paragraph{A common kernel} Using $\bLam^\circ\!:\!\bchi=2m\bchi$ and the symmetry of $\bchi$ on each index pair, the non-local parts of all four blocks of $\bsM=\avg{\bV\boldsymbol{\mathcal G}^\circ \bV}$ contain the single fourth-rank kernel
\begin{equation}
X_{ij\alpha\beta}(\mathbf p)=\avg{\chi_{ijkl}\,\mathcal T_{k\gamma l\delta}(\mathbf p)\,\chi_{\gamma\delta\alpha\beta}}
\end{equation}
and differ only in their external vertices,
\begin{equation}
\begin{gathered}
\bsM_{\tau\tau}=\omega\,\bX,\qquad (\bsM_{v\tau})_{i,\alpha\beta}=-2m\,p_j\,X_{ij\alpha\beta},\\
(\bsM_{vv})_{i\alpha}=\frac{p_jp_\beta}{\omega}\left[\avg{\chi_{ijkl}\chi_{kl\alpha\beta}}+4m^2X_{ij\alpha\beta}\right].
\end{gathered}
\label{eq:Xblocks}
\end{equation}
In the last expression $k$ and $l$ are summed, so the bracket is a fourth-rank tensor in $i,j,\alpha,\beta$ and the contraction with $p_jp_\beta$ leaves the free indices $i$ and $\alpha$. The first term of $\bsM_{vv}$ is the local term of Eq.~\eqref{eq:covprod}. By Eq.~\eqref{eq:Cexp} it equals $(p^2/\omega)(c_P^2-\bar c_P^{\,2})$ for a wave of type $P$.

\paragraph{Sectors} Take $\mathbf p=p\hat{\mathbf z}$ and the normalized stress tensors $\hat{\mathbf e}_L=(2\hat{\mathbf z}\hat{\mathbf z}-\hat{\mathbf x}\hat{\mathbf x}-\hat{\mathbf y}\hat{\mathbf y})/\sqrt6$ and $\hat{\mathbf e}_T=(\hat{\mathbf x}\hat{\mathbf z}+\hat{\mathbf z}\hat{\mathbf x})/\sqrt2$. Because $\bchi$ is traceless, $\bX$ annihilates the dilatation and by symmetry about $\hat{\mathbf z}$ it maps $\hat{\mathbf e}_L$ and $\hat{\mathbf e}_T$ to multiples of themselves. Write $X_L=\hat{\mathbf e}_L\!:\!\bX\!:\!\hat{\mathbf e}_L$ and $X_T=\hat{\mathbf e}_T\!:\!\bX\!:\!\hat{\mathbf e}_T$. Since $\hat{\mathbf z}\hat{\mathbf z}=\tfrac13\bI+\sqrt{2/3}\,\hat{\mathbf e}_L$ and the symmetric part of $\hat{\mathbf x}\hat{\mathbf z}$ is $\hat{\mathbf e}_T/\sqrt2$, the non-local blocks in the two sectors are
\begin{align}
L:&\quad \bsM_{\tau\tau}=\omega X_L,\quad \bsM_{v\tau}=-2\sqrt{\tfrac23}\,m\,p\,X_L,\quad \bsM^{\mathrm{nl}}_{vv}=\tfrac83\,\frac{m^2p^2}{\omega}X_L, \label{eq:blocksL}\\
T:&\quad \bsM_{\tau\tau}=\omega X_T,\quad \bsM_{v\tau}=-\sqrt2\,m\,p\,X_T,\quad \bsM^{\mathrm{nl}}_{vv}=2\,\frac{m^2p^2}{\omega}X_T .
\end{align}
In the same basis the bare couplings are $B^\circ_L=-\sqrt{8/3}\,m\,p$ to $\hat{\mathbf e}_L$ and $B^\circ_T=-\sqrt2\,m\,p$ to $\hat{\mathbf e}_T$. The longitudinal velocity also couples to the dilatation with strength $-\sqrt{K_b}\,p$, which the self-energy does not modify.

\paragraph{The scalars $X_L$ and $X_T$} The second-order combination of Section~\ref{sec:Bourret}, $\omega\bsM^{\mathrm{nl}}_{vv}+2\bB^\circ\bsM_{v\tau}+\bB^\circ\bsM_{\tau\tau}\bB^\circ/\omega$, equals $(\tfrac83+\tfrac{16}{3}+\tfrac83)m^2p^2X_L=\tfrac{16}{3}\bar c_T^{\,2}p^2X_L$ for $L$ and $(2+4+2)m^2p^2X_T=4\bar c_T^{\,2}p^2X_T$ for $T$. By Eq.~\eqref{eq:reduced} it must equal $-\bar\sigma_P$ and $\bar\sigma_L=8\bar c_T^{\,2}p^2Q_L$, $\bar\sigma_T=4\bar c_T^{\,2}p^2Q_T$ by Eq.~\eqref{eq:red}. Hence
\begin{equation}
X_L=-\tfrac32\,Q_L,\qquad X_T=-Q_T .
\end{equation}
The functions $Q_P$ contain the factor $1/525$ of the cubic orientation average through the standard angular polynomials $(9,6,1)$, $(15,6,-1)$ and $(24,3,1)$.

\paragraph{Collapse} Inserting these values,
\begin{align}
L:&\quad\bsM_{vv}=\frac{p^2}{\omega}\left[c_L^2-\bar c_L^{\,2}-2\bar c_T^{\,2}Q_L\right],\quad \bsM_{v\tau}=\sqrt{6}\,m\,p\,Q_L,\quad \bsM_{\tau\tau}=-\tfrac32\,\omega\,Q_L ,\\
T:&\quad\bsM_{vv}=\frac{p^2}{\omega}\left[c_T^2-\bar c_T^{\,2}-\bar c_T^{\,2}Q_T\right],\quad \bsM_{v\tau}=\sqrt2\,m\,p\,Q_T,\quad \bsM_{\tau\tau}=-\omega\,Q_T .
\end{align}
In each sector the non-local self-energy is of rank one, $\bsM^{\mathrm{nl}}_{vv}\bsM_{\tau\tau}=\bsM_{v\tau}^2$, so the terms quadratic in $Q$ cancel in the exact Schur complement. For the longitudinal sector, after removing the unmodified dilatation channel, the determinant is
\begin{equation}
\left[\omega^2-p^2\left(c_L^2-\tfrac43\bar c_T^{\,2}\right)+2\bar c_T^{\,2}p^2Q_L\right]\left(1+\tfrac32Q_L\right)-\tfrac43\bar c_T^{\,2}p^2\left(1-\tfrac32Q_L\right)^2=0 ,
\end{equation}
which reduces to $(\omega^2-p^2c_L^2)(1+\tfrac32Q_L)+8\bar c_T^{\,2}p^2Q_L=0$. The transverse sector gives $(\omega^2-p^2c_T^2)(1+Q_T)+4\bar c_T^{\,2}p^2Q_T=0$ in the same way. These are Eq.~\eqref{eq:full}. The block values were confirmed against the numerically constructed $9\times9$ self-energy to machine precision.

\section{Misprints in the Stanke--Kino shear equation}
\label{app:SK}

Rewriting Eq.~\eqref{eq:dT} in the variables of Ref.~\cite{StankeKino} and comparing coefficient by coefficient with their Eq.~(102) and with the corresponding equation of Stanke's dissertation \cite{StankeThesis} gives Table~\ref{tab:SK}. With all four entries corrected, the printed equation and Eq.~\eqref{eq:dT} agree to $4\times10^{-15}$ at five complex test points. The longitudinal equation of the dissertation agrees with Eq.~\eqref{eq:dL} as printed. The spurious factor $\tfrac12$ matters most in the Rayleigh regime, where the $1/x_s^4$ term dominates. Table~\ref{tab:SK} lists each term without its sign. The cubic term enters its bracket with a minus sign in all versions.

\begin{table}[!htbp]
\centering
\caption{Terms of the shear equation that differ between printed versions.}
\label{tab:SK}
\begin{tabular}{@{}p{0.27\textwidth}p{0.21\textwidth}p{0.21\textwidth}p{0.21\textwidth}@{}}
\toprule
Term & Journal Eq.~(102) & Dissertation & Correct\\
\midrule
Argument of second arctangent & $x_s/(1+\ii x_{0s})$ & $x_s/(2+\ii x_{0s})$ & $x_s/(2+\ii x_{0s})$\\
$1/x_s^3$ bracket, first arctangent & $48-24x_{0l}^2+9x_{0l}^4$ & $48-24x_{0l}^2-9x_{0l}^4$ & $48-24x_{0l}^2-9x_{0l}^4$\\
Cubic term, $1/x_s^2$ bracket & $\tfrac{\ii}{3}(13x_{0l}^3+14x_{0s}^3)$ & $\tfrac{2\ii}{3}(13x_{0l}^3+14x_{0s}^3)$ & $\tfrac{2\ii}{3}(13x_{0l}^3+14x_{0s}^3)$\\
Quadratic term, $1/x_s^4$ bracket & $16(x_{0l}^2-x_{0s}^2)/2$ & $16(x_{0l}^2-x_{0s}^2)/2$ & $16(x_{0l}^2-x_{0s}^2)$\\
\bottomrule
\end{tabular}
\end{table}

\clearpage
\biboptions{sort&compress}

\end{document}